\documentclass[preprint,12pt,authoryear,nopreprintline]{elsarticle}

\usepackage{amssymb}
\usepackage{amsmath}
\usepackage[T1]{fontenc}
\usepackage{lmodern}
\usepackage{booktabs}   %
\usepackage{multirow}
\usepackage{array}
\usepackage{xcolor}
\usepackage{colortbl}
\usepackage{soul}       %
\usepackage[labelfont=bf,labelsep=space]{caption}
\usepackage[section]{placeins} %
\usepackage{xurl}
\usepackage{hyperref}   
\usepackage{xspace}
\usepackage{adjustbox}

\usepackage{pifont}
\usepackage{harveyballs}

\definecolor{checkgreen}{RGB}{0,140,60}
\definecolor{crossred}{RGB}{200,30,30}

\newcommand{\cmark}{\textcolor{checkgreen}{\ding{51}}}  %
\newcommand{\xmark}{\textcolor{crossred}{\ding{55}}}    %
\newcommand{\pmark}{\raisebox{-0.2em}{\harveyBallHalf[0.6em]}}             %

\newcommand{\ourtool}{FineCR\xspace}

\newif\ifshowcomments
\showcommentstrue   %

\usepackage{tcolorbox}

\newcommand{\rqboxc}[1]{\begin{tcolorbox}[left=2pt,right=2pt,top=2pt,bottom=2pt,colback=gray!4,colframe=gray!40!black,before skip=6pt,after skip=7pt]#1\end{tcolorbox}}

\begin{document}

\begin{frontmatter}

\title{\ourtool: A Fine-Grained Benchmark for Evaluating LLMs on Raising Code Review and its Resolution}

\author[1]{Taufiqul Islam Khan}
\ead{khanti@myumanitoba.ca}

\author[1]{Shaowei Wang}
\ead{shaowei.wang@umanitoba.ca}

\author[2]{Haoxiang Zhang}
\ead{haoxiang.zhang@acm.org}

\author[3]{Muhammad Asaduzzaman}
\ead{masaduzz@uwindsor.ca}

\affiliation[1]{organization={University of Manitoba, Department of Computer Science},
            country={Canada}}

\affiliation[2]{organization={Queen's University, School of Computing},
            country={Canada}}

\affiliation[3]{organization={University of Windsor, School of Computer Science},
            country={Canada}}
            
\begin{abstract}
Large language models (LLMs) are used in code review to write review comments and to revise code accordingly. However, existing benchmarks cover only one of these tasks and do not manually trace each reference comment to its resolution commit. We present \ourtool, a fine-grained benchmark that evaluates LLMs on both tasks using the same review comments. \ourtool contains 500 actionable review comments from 240 real pull requests in 10 Python repositories of SWE-bench, grouped into 349 instances. Each comment is manually verified, labeled with one of 14 fine-grained criteria from industry review guidelines and traced to its resolution commit. We evaluate review comment generation with an issue-level LLM-as-a-Judge and review comment resolution with the Review-Requirement Satisfaction Judge (RRSJ). Our evaluation of GPT-5.6 Luna, Qwen3-Coder-30B-A3B and Qwen3.5-9B shows that all three models perform much worse in raising the reviewer's issues than in resolving them. The models raise every reviewer issue in 45.8\%, 25.8\% and 26.4\% of the instances, whereas their candidate patches are judged correct in 86.0\%, 57.3\% and 46.4\%, respectively. Across the fine-grained criteria, the models raise requests for tests most often but rarely notice that existing tests do not verify the intended behavior.
\end{abstract}


\end{frontmatter}

\section{Introduction}
\label{sec:introduction}

Code review is an essential practice in both open-source and industrial software development \citep{bosu2016process,mcintosh2016empirical}. It involves two basic tasks: 1) \textit{Review Comment Generation}, where reviewers read a developer’s code changes and comments on them, and 2) \textit{Review Comment Resolution}, where the developer revises the code to address those comments. LLM-based tools have made substantial progress in supporting both tasks of code review. On the review comment generation, pre-trained models and LLMs generate review comments \citep{LP1,LP3,LP6,LP38}, and fine-tuned LLMs produce comments that are more accurate and easier for developers to understand \citep{IntroPaper2}. On review comment resolution, LLM-based tools revise code to address reviewer comments \citep{LP34,LP11}. These tools are increasingly used in industry. For example, in an industrial case study, developers marked 73.8\% of the comments from an LLM-based review tool as resolved \citep{LP16}.

As LLMs take on these review tasks, it becomes important to measure how well they perform. Several recent benchmarks evaluate LLMs on code review using real pull requests (Table~\ref{tab:benchmark-comparison}). SWR-Bench~\citep{LP19} uses an LLM to check whether a generated review covers the issues in a structured ground truth. CodeFuse-CR-Bench~\citep{LP10} combines rule-based checks with model-based judgments of review quality. ContextCRBench~\citep{LP25} enriches review data with issue and pull request descriptions. AACR-Bench~\citep{IntroPaper7} augments human review comments with expert-verified issues found by LLMs. CodeReviewQA~\citep{LP9} targets the developer's side of review and evaluates code refinement through exact match and code review comprehension through multiple-choice questions. However, those benchmarks have several limitations. 
\textit{\textbf{1) Each benchmark covers only one side of code review.}} SWR-Bench, CodeFuse-CR-Bench, ContextCRBench and AACR-Bench evaluate review comment generation but not whether a model can resolve a reviewer's comment. CodeReviewQA evaluates code refinement but not comment generation, and it scores fixes only by exact match with the developer's revision, which penalizes correct fixes written differently. No benchmark can therefore compare how well a model raises a concern with how well it resolves the same concern.
\textit{\textbf{2) No benchmark labels each comment with the fine-grained concern it raises.}} Existing labels are absent or coarse: CodeFuse-CR-Bench labels the problem domain of a whole pull request, AACR-Bench uses four broad issue categories, SWR-Bench uses eleven change types, CodeReviewQA records only whether a change adds, deletes or modifies code, and ContextCRBench provides no labels. None of them uses the review criteria that industry guidelines ask reviewers to check, so they cannot reveal which kinds of review concerns a model handles well and which it misses.
\textit{\textbf{3) Reference comments are not manually verified as actionable and linked to their resolution.}} A reliable reference comment should request a change and be traced to the code change that resolves it, yet no comment generation benchmark manually verifies either property for each comment. CodeFuse-CR-Bench infers resolution from heuristic rules, such as whether the commented lines change in the merged commit, SWR-Bench links issues to fixing commits with an LLM and verifies them manually for each pull request rather than each comment, AACR-Bench only requires each pull request to contain at least one comment that led to a code change, and ContextCRBench removes comments whose commented lines are changed by a later commit. None of them manually traces each reviewer comment to the commit that resolves it.  

\begin{table}[!htbp]
\centering
\scriptsize
\renewcommand{\arraystretch}{1.1}
\setlength{\tabcolsep}{3pt}
\resizebox{\columnwidth}{!}{%
\begin{tabular}{|>{\raggedright\arraybackslash}p{2.3cm}|>{\raggedright\arraybackslash}p{2.2cm}|>{\raggedright\arraybackslash}p{2.3cm}|>{\centering\arraybackslash}p{1.6cm}|>{\centering\arraybackslash}p{1.6cm}|>{\raggedright\arraybackslash}p{2.6cm}|>{\raggedright\arraybackslash}p{2.6cm}|}
\hline
\rowcolor{gray!20}
\textbf{Benchmark} & \textbf{Data Points} & \textbf{Granularity} & \textbf{Review Comment Generation} & \textbf{Review Comment Resolution} & \textbf{Fine-Grained Criterion Label per Comment} & \textbf{Verified Issue Resolution  per Comment} \\
\hline
SWR-Bench\newline\citep{LP19} & 1,000 pull requests\newline 12 repositories\newline Python & Pull request & \cmark & \xmark & \pmark\ (11 change types) & \pmark\ (linked by an LLM, verified manually per pull request) \\ \hline
\rowcolor{gray!10}
CodeFuse-CR-Bench\newline\citep{LP10} & 601 instances\newline 70 repositories\newline Python & Commit of a pull request & \cmark & \xmark & \xmark\ & \pmark\ (heuristic rules) \\ \hline
ContextCRBench\newline\citep{LP25} & 67,910 entries\newline 90 repositories\newline 9 languages & Diff hunk and code line & \cmark & \xmark & \xmark & \xmark \\ \hline
\rowcolor{gray!10}
AACR-Bench\newline\citep{IntroPaper7} & 200 pull requests\newline 50 repositories\newline 10 languages & Pull request, with comments on diff hunks & \cmark & \xmark & \pmark\ (4 issue categories) & \xmark\ (pull request level filter only) \\ \hline
CodeReviewQA\newline\citep{LP9} & 900 examples\newline 199 repositories\newline 9 languages & Code hunk with one review comment & \xmark & \cmark & \xmark\  & \cmark\ (manual curation) \\ \hline
\rowcolor{gray!10}
\textbf{Ours} & 349 instances\newline 10 repositories\newline Python & Review round with its review comments & \cmark & \cmark & \cmark\ (14 criteria in 5 categories, from industry review guides) & \cmark\ (manually traced to the resolution commit) \\ \hline
\end{tabular}
}
\caption{Comparison of recent LLM-era code review benchmarks with our benchmark. \cmark: supported; \pmark\,: partially supported; \xmark: not supported.}
\label{tab:benchmark-comparison}
\end{table}

To address these gaps, we present \ourtool, a code review benchmark that evaluates LLMs on both sides of code review using the same review comments. In review comment generation (Task A), the model acts as the reviewer and writes review comments on a code change. In review comment resolution (Task B), the model acts as the developer and changes the code to address the reviewer's comments.

We built \ourtool from the pull requests in the test split of SWE-bench~\citep{jimenez2023swe}. For each pull request, we extracted its commits, reviews and discussion, and we split its history into review rounds. To label the concern that each review comment raises, we derived 14 fine-grained criteria from the code review guidelines published by Google~\citep{googlelookingfor,googlestandard}, Microsoft~\citep{msinclusion}, and Swimm~\citep{swimmchecklist}, and we grouped them into five high-level categories. We then used an LLM-based pipeline to identify, label, and link the review comments, and we manually verified all its outputs, which yielded 500 review comments from 240 pull requests in 10 repositories. Each labeled comment requests a change, matches one fine-grained criterion, and has been resolved by the developer in a later commit of the same pull request. Because the developer addresses the comments of a review round together, we grouped the comments into 349 instances, one for each review round. An instance contains all benchmark comments of one review round, and these comments can raise different fine-grained criteria. Each instance has two forms of ground truth: the ground-truth comments, which are the reviewer's comments in the instance, and the ground-truth patch, which is the code change that the developer made to address them. We manually verified every ground-truth patch to ensure that it contains only the changes that address its comments.

Both tasks are evaluated on these instances. In Task A, the model sees the pull request as the reviewer saw it at that review round, and an issue-level LLM-as-a-Judge checks whether the generated comments raise the issues in the ground-truth comments. In Task B, the model receives the ground-truth comments and the code that the reviewer commented on. We introduce the Review-Requirement Satisfaction Judge (RRSJ), an LLM-as-a-Judge that checks whether the patch meets each requirement stated in the review comments and uses the developer's patch only as one possible solution.

To build the benchmark at scale, we have built a multi-agent LLM annotation pipeline. A screener agent decides whether a comment is actionable. A classifier agent assigns one of the 14 fine-grained criteria. A linker agent finds the resolution commit of the comment, i.e., the later commit that resolves it. We have evaluated the pipeline against the manually verified labels of the 500 benchmark comments, and it agrees closely with them. The screener marks 498 of the 500 benchmark comments as actionable (99.6\%). The classifier assigns the correct fine-grained criterion to 90.8\% of the comments. The linker finds a correct resolution commit for 90.4\% of the comments.

For the model evaluation, we have run the commercial model GPT-5.6 Luna from OpenAI and the open-weight models Qwen3-Coder-30B-A3B and Qwen3.5-9B through the mini-SWE-agent framework \citep{minisweagent}. The results show a clear gap between the two tasks. All three models perform much worse in review comment generation (Task A) than in review comment resolution (Task B). In review comment generation (Task A), GPT-5.6 Luna achieves the highest CorrectRate and raises every reviewer issue in 45.8\% of the 349 instances, compared with 25.8\% for Qwen3-Coder-30B-A3B and 26.4\% for Qwen3.5-9B. The precision of the three models is between 13.4\% and 30.0\%, which indicates that most generated comments match no reviewer issue. In review comment resolution (Task B), RRSJ (LLM-as-a-Judge) judges the candidate patch Correct for 86.0\%, 57.3\% and 46.4\% of the instances for GPT-5.6 Luna, Qwen3-Coder-30B-A3B and Qwen3.5-9B, respectively.
The main contributions of this paper are as follows:

\begin{itemize}
  \item We present a code review benchmark of 500 actionable review comments from 240 pull requests in the test split of SWE-bench. Each comment is labeled with one of 14 fine-grained criteria derived from industry review guidelines and is traced to its resolution commit, i.e., the later commit in which the developer has resolved it. The comments are grouped into 349 instances, one for each review round, and each instance has ground-truth comments and a ground-truth patch.
  \item We build a multi-agent LLM annotation pipeline that screens review comments for actionability, assigns a fine-grained criterion and links each comment to its resolution commit. Evaluated against the manually verified labels, the pipeline assigns the correct fine-grained criterion to 90.8\% of the comments and finds a correct resolution commit for 90.4\% of them.

  \item We evaluate three LLMs on review comment generation (Task A) with an issue-level LLM-as-a-Judge, which checks whether the generated comments raise the issues that the human reviewer has raised. We report the results for each fine-grained criterion and each high-level category.
  \item We evaluate the same three LLMs on review comment resolution (Task B) with RRSJ (LLM-as-a-Judge), which checks whether the candidate patch meets the requirements stated in the review comments. We report the results for each fine-grained criterion and each high-level category.

\end{itemize}
\section{Background and Related Work}
\label{sec:background}

\subsection{Review guidelines and review analysis}
\label{sec:bg-guidelines}

Code review is a critical step before merging code changes. Practitioner guides specify in advance what reviewers should check. The Google Engineering Practices Documentation~\citep{googlelookingfor,googlestandard} asks reviewers to check the design of a change, its functionality and edge cases, unnecessary complexity and over-engineering, the presence and validity of tests, naming, code comments, style and documentation. The Microsoft ISE Engineering Fundamentals Playbook~\citep{msinclusion} adds advice on handling coding style, and the Swimm checklist~\citep{swimmchecklist} adds non-functional concerns: performance, error handling and logging, and the reuse and management of dependencies. We derive our 14 fine-grained criteria from these guides and group them into five high-level categories (Section~\ref{sec:taxonomy}). 

Several studies have analyzed what reviewers ask for~\citep{bacchelli2013expectations,LP31,LP40}. For instance, \citet{bacchelli2013expectations} classified 570 review comments at Microsoft into nine categories. They found Code improvements, such as better coding practices or readability, form the largest category (29\%), whereas defects account for only 14\%. For LLM-generated comments, developers resolve comments about readability, bugs and maintainability more often than comments about code design~\citep{LP27}. %
Human comments are also not always reliable references. 
\citet{LP31} defined nine quality criteria for review comments, such as relevance, actionability and specificity, and found that fewer than 10\% of the comments in existing benchmarks are of high quality for automation. Open-source review datasets also contain many vague or non-actionable comments~\citep{LP40}. We therefore keep only comments that are actionable and that the developer has resolved in a later commit of the same pull request.

\subsection{Review comment generation and its evaluation}
\label{sec:bg-generation}

Research on modern code review and its automation has been summarized in several literature reviews~\citep{related6,related5,related4}, and review comment generation has become the main focus of recent LLM-era benchmarks~\citep{khan2026surveycodereviewbenchmarks}. The benchmarks in Table~\ref{tab:benchmark-comparison} evaluate this task on real pull requests and differ mainly in how they build their reference comments and in what context they give the model. SWR-Bench extracts issues from review discussions with an LLM and verifies them manually~\citep{LP19}. CodeFuse-CR-Bench selects comments with heuristic rules~\citep{LP10}. ContextCRBench filters comments with rules and an LLM and enriches them with issue and pull request descriptions~\citep{LP25}. AACR-Bench argues that raw pull request comments are an incomplete ground truth, because pull requests are often under-reviewed, and adds LLM-generated, expert-verified comments that increase issue coverage by 285\%~\citep{IntroPaper7}. 

The evaluations of LLMs on these benchmarks reveal three findings. First, comment generation remains difficult, and models raise many comments that match no real issue. On SWR-Bench, the best combination of a review method and an LLM achieves an F1 score of only 19.38\%, mainly because of low precision~\citep{LP19}. Second, performance depends on the type of feedback. Models detect functional changes more reliably than evolutionary changes such as maintainability improvements (F1 of 26.20\% for logic changes, compared with at most 16.45\% for any evolutionary change type)~\citep{LP19}. Third, performance depends on context. Textual context such as issue and pull request descriptions improves performance~\citep{LP25}, and the effect of context varies with the LLM and the use of an agent~\citep{LP10,IntroPaper7}.

Those benchmarks leave two questions open. First, the effect of feedback type is measured only at a coarse level, such as functional versus evolutionary changes, so it remains unclear which specific review concerns models handle well. Second, no benchmark manually verifies, for each reference comment, that the developer acted on it, so it remains unclear whether models raise the issues that matter enough for developers to fix. \ourtool addresses both questions. It labels each comment with one of 14 fine-grained criteria, and it keeps only the comments that the developer has resolved. This makes \ourtool complementary to, rather than a replacement for, benchmarks such as AACR-Bench that aim for broad issue coverage.

\subsection{Review comment resolution}
\label{sec:bg-resolution}

In review comment resolution, a model receives a review comment and the code that the reviewer commented on, and it changes the code to address the comment. At Google, \citet{IntroPaper3} trained a model on tens of millions of code reviews and tuned it to predict exactly the edit that the developer made. Their study shows that this evaluation target is too narrow. On a curated set of about 100 examples, some model edits were better than the recorded ground truth, and several correct answers often existed for one example. A change can also touch the right code without doing what the reviewer asked. The model sometimes resolved a comment by adding a to-do note or by deleting large blocks of code, and the deployed system had to filter out such edits. Certain benchmarks, such as CodeReviewQA, support this task~\citep{LP9}. It evaluates code refinement by exact match with the developer's revision and by three multiple-choice steps: recognizing the type of change, locating where to change the code and identifying the correct solution. Across 72 LLMs, the ranking by exact match does not always agree with the ranking on these steps, which shows that a single text-matching score can hide whether a model understood the comment~\citep{LP9}. More generally, most benchmarks compare an output with a single reference, which underrates valid outputs that are written differently~\citep{khan2026surveycodereviewbenchmarks}.

These studies show that resolution should be judged by whether a change satisfies the reviewer's request, not by how closely it matches the developer's change. Yet the only resolution benchmark still scores fixes by exact match. No benchmark checks whether a patch meets each requirement of a review comment or detects destructive changes, and none reports resolution results for each kind of review concern. \ourtool addresses these gaps in Task B.
It introduces RRSJ, an LLM judge that splits the review comments into separate requirements, checks the patch against each one using the developer's patch only as one possible solution, and flags destructive changes. A patch that resolves a comment differently from the developer can therefore still be judged correct, and a patch that only looks similar to the developer's change is not rewarded.
\section{Benchmark Construction}
\label{sec:benchmark}

\begin{figure}[!htbp]
\centering
\includegraphics[width=\columnwidth]{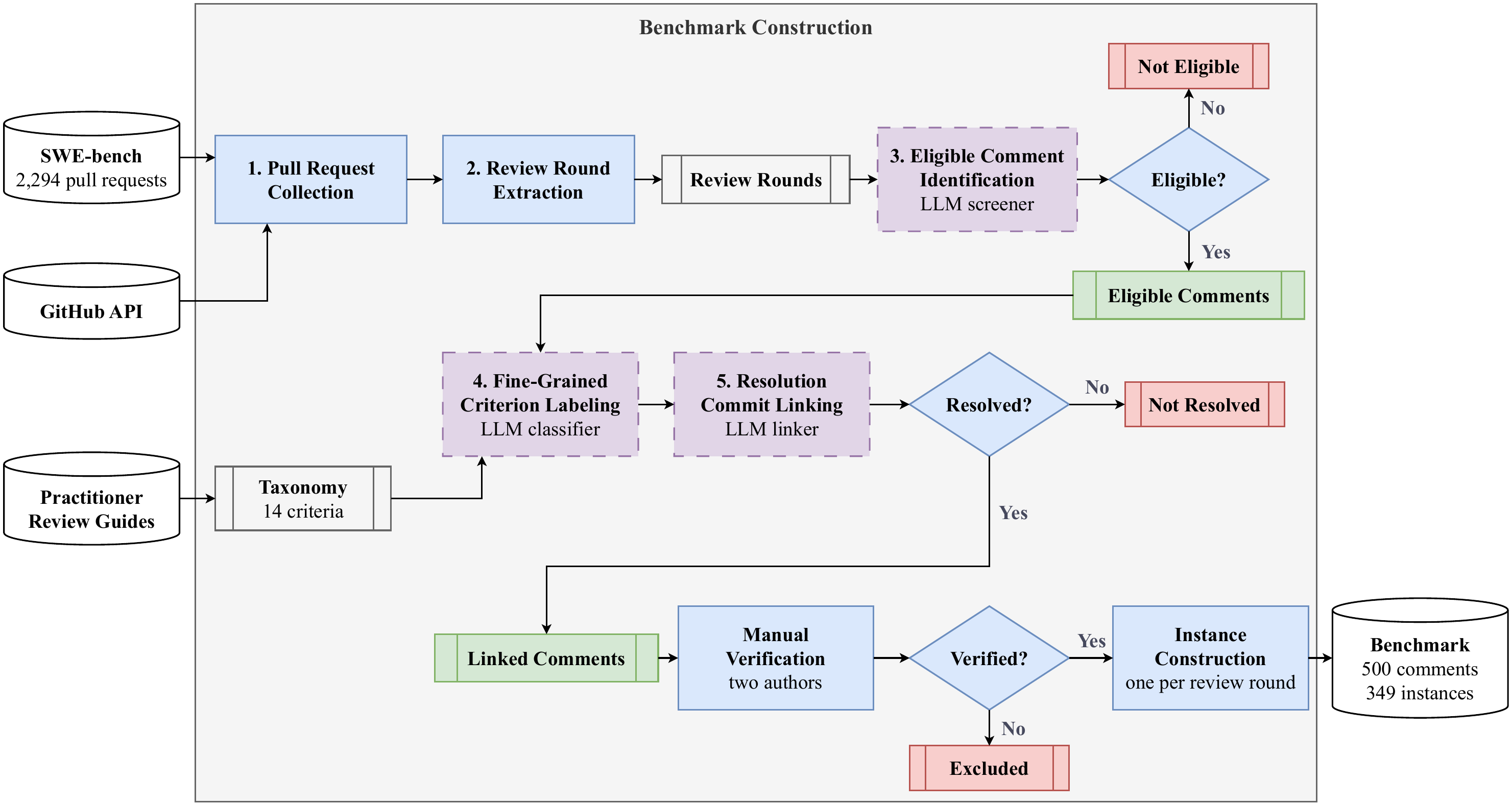}
\caption[Overview of the benchmark construction pipeline.]{Overview of the benchmark construction pipeline.}
\label{fig:construction-overview}
\end{figure}

Figure~\ref{fig:construction-overview} gives an overview of our benchmark construction pipeline. Starting from the pull requests in SWE-bench, the pipeline 1) collects each pull request with its full review history (Section~\ref{sec:data-source}), 2) splits this history into review rounds (Section~\ref{sec:rounds}), 3) identifies the eligible review comments in each round (Section~\ref{sec:actionable}), 4) labels each eligible comment with a fine-grained review criterion (Section~\ref{sec:taxonomy}) and 5) links each labeled comment to the commit that resolves it (Section~\ref{sec:linking}). Steps 3 to 5 are supported by LLM-based agents. To ensure the quality of the benchmark, we manually verified all their outputs, which yields 500 benchmark comments and their corresponding resolution commits (Section~\ref{sec:labeling}), and construct benchmark instances (section~\ref{sec:instances}).

\subsection{Pull request collection}
\label{sec:data-source}

We built the benchmark from the pull requests in the test split of SWE-bench~\citep{jimenez2023swe}, which contains 2,294 entries. Each entry corresponds to one GitHub pull request. Its repository and pull request number allow us to retrieve its full review history. For each pull request, we cloned its repository and used the GitHub API to retrieve 1) its metadata, 2) its commits and 3) its timeline events, such as submitted reviews, inline review comments and discussion conversation under the pull request.

\subsection{Review round extraction}
\label{sec:rounds}

A pull request often goes through several rounds of review before it is merged. We therefore split the history of each pull request into \textit{review rounds}, which later form the instances of our benchmark (Section~\ref{sec:instances}). A review round consists of one or more consecutive commits followed by the reviewer feedback on them, where feedback is either a submitted review or a comment in the discussion thread of the pull request. The round ends when the author pushes the next commit, which starts a new round. The submitted commits before review of a round are its \textit{head commit(s)}, which hold the code that the reviewer has commented on, and the commits of later rounds are candidates for resolving these comments. The review comments of a round are of two types, depending on where GitHub stores them. An \textit{inline comment} is attached to a file and a line of the diff. A \textit{general comment} is not attached to any line; it is either the body text of a submitted review or a comment in the discussion thread of the pull request. We kept both types for the following steps.

\begin{figure}[!htbp]
\centering
\includegraphics[width=\columnwidth]{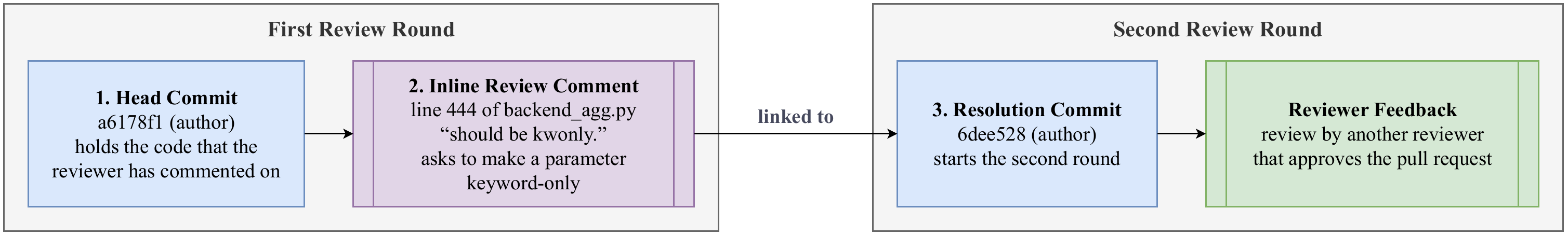}
\caption[Example of two review rounds in matplotlib pull request 25430.]{Example of two review rounds in matplotlib pull request 25430.}
\label{fig:review-round-example}
\end{figure}

For example, as shown in Figure~\ref{fig:review-round-example}, in matplotlib pull request 25430, the author pushed commit \texttt{a6178f1}. A reviewer then submitted a review with an inline comment on line 444 of the file \texttt{backend\_agg.py}, which asks to make a parameter keyword-only (``should be kwonly.''). The first review round therefore consists of this commit and this comment, and its head commit is \texttt{a6178f1}. The author then pushed commit \texttt{6dee528}, which starts the second round. This commit is a candidate for resolving the comment of the first round. In this example, the comment is later linked to this commit as its resolution commit (Section~\ref{sec:linking}). The second round consists of \texttt{6dee528} and the next reviewer provides feedback on it, which is a review by another reviewer that approves the pull request.  %

We skipped a review round when its diff is longer than 1,000 lines or when its files cannot be extracted, and we skipped a pull request when it has no review round or when all of its review rounds are skipped. We also left out binary files, such as images, because Git does not show their changes line by line. Of the 2,294 pull requests, 195 have no review round and 74 have only skipped review rounds, which leaves 2,025 pull requests with 3,763 review rounds 

\subsection{Eligible comment identification}
\label{sec:actionable}

Within each review round, we identified the comments that can serve as references for both tasks. A comment is \textit{eligible} if it meets two criteria.

\textit{EC1: Actionable.} The comment asks for, or clearly implies, a change to the code, tests, documentation or design. Actionable comments include explicit requests, questions that point to a possible issue, optional or ``nit'' suggestions and GitHub suggestion blocks. A comment is not actionable if it only approves the change, thanks the developer, reports a status or discusses a topic without implying any change.

\textit{EC2: Reviewer-generated.} The comment is written by a real reviewer. Comments by the author of the pull request are responses rather than reviewer feedback, and comments from automated accounts, whose names end in \texttt{[bot]}, are not human review. We removed both during extraction.

To identify actionable comments (EC1) at scale, we developed an LLM-based \textit{screener}. 
It takes the review comment and its context, which includes the pull request information (e.g., title and description) and the review round of the comment (e.g., its commits, other comments and references from other issues and pull requests). Its output is a decision, actionable or not actionable, with a one-sentence reason. Two design choices keep its output reliable. First, because some comments begin with approval and request a change only later, we ask the model to read the whole comment and to treat it as actionable if any part of it contains a request. Second, the pipeline retries a failed call up to three times in total, and it marks a comment as not actionable if all calls fail or the decision is invalid, so that uncertain comments do not enter the benchmark.

\subsection{Fine-grained criterion labeling}
\label{sec:taxonomy}

\begin{table}[!htbp]
\centering
\scriptsize
\renewcommand{\arraystretch}{1.1}
\setlength{\tabcolsep}{3pt}
\resizebox{\columnwidth}{!}{%
\begin{tabular}{|>{\raggedright\arraybackslash}p{2.3cm}|>{\raggedright\arraybackslash}p{2.6cm}|>{\raggedright\arraybackslash}p{4.8cm}|>{\raggedright\arraybackslash}p{4.8cm}|}
\hline
\rowcolor{gray!20}
\textbf{High-Level Category} & \textbf{Fine-Grained Criterion} & \textbf{Definition} & \textbf{Reviewer Question} \\
\hline
Design \& Architecture & Design focus & The comment concerns the overall design of the change and how it fits into the system, not only line-level details. & Does the comment raise/evaluate the overall design or system fit (not only line-level mechanics)? \\ \hline
\rowcolor{gray!10}
 & Functionality \& requirements & The comment checks that the change does what the developer intends and meets its requirements. & Does the comment verify that the change implements the intended behavior/requirements? \\ \cline{2-4}
\rowcolor{gray!10}
\multirow{-2}{=}{Correctness \& Behavior} & Edge cases \& failure scenarios & The comment points to edge cases such as unusual inputs, error scenarios or concurrency problems that the change must handle. & If the comment is about behavior/correctness, does it mention edge cases, error scenarios, or concurrency hazards? \\ \hline
 & Complexity as understandability risk & The comment says that the code is too complex to be understood quickly by readers, which makes bugs more likely. & If the comment critiques complexity, does it frame complexity in terms of understandability and bug risk? \\ \cline{2-4}
 & Avoid over-engineering & The comment asks the developer to solve the current problem instead of adding speculative generality for the future. & Does the comment push back on speculative future-proofing in favor of solving current requirements? \\ \cline{2-4}
 & Naming clarity & The comment asks for names that communicate the purpose of an item while staying easy to read. & If the comment is about naming, does it push toward names that communicate purpose without harming readability? \\ \cline{2-4}
 & Comments explain ``why'' & The comment asks for code comments that explain the intent or reasoning behind the code, not what the code does. & If the comment is about code comments, does it encourage comments that explain intent/reasoning rather than restating code? \\ \cline{2-4}
 & Coding standards / style guide grounded & The comment asks the code to follow an agreed style guide or coding standard rather than personal taste. & If the comment is about style/standards, is it grounded in an agreed standard (style guide/coding standard) rather than taste? \\ \cline{2-4}
\multirow{-6}{=}{Readability, Maintainability \& Standards} & Documentation requested/updated when needed & The comment asks for documentation to be added or updated when the change affects how the code is used, built, tested or released. & If the change affects usage/build/test/release, does the comment ensure documentation is updated (or request it)? \\ \hline
\rowcolor{gray!10}
 & Ask for appropriate tests & The comment asks for unit, integration or end-to-end tests that suit the change. & Does the comment request unit/integration/e2e tests when appropriate? \\ \cline{2-4}
\rowcolor{gray!10}
\multirow{-2}{=}{Testing \& Verification} & Test validity (not just presence) & The comment checks that the tests are meaningful and really verify the behavior, not only that tests exist. & If the comment discusses tests, does it check that tests are meaningful/valid (not superficial)? \\ \hline
 & Performance \& efficiency awareness & The comment points to performance bottlenecks or inefficiencies and asks for an improvement or a justification. & If the comment concerns performance, does it surface bottlenecks/inefficiencies and ask for appropriate improvements/justification? \\ \cline{2-4}
 & Error handling \& logging & The comment asks for proper error handling or logging so that problems can be debugged. & If the comment concerns reliability, does it address error handling/logging for debuggability? \\ \cline{2-4}
\multirow{-3}{=}{Risk \& Non-Functional} & Dependencies \& reuse & The comment concerns the reuse of existing libraries or components and the management of dependencies. & If the comment concerns dependencies, does it address reuse and dependency management quality (up-to-date, secure, maintained)? \\ \hline
\end{tabular}
}
\caption{Fine-grained criteria and high-level categories derived from practitioner code review guides.}
\label{tab:criteria}
\end{table}

Different kinds of review concerns pose different challenges, so we labeled each eligible comment with the concern that it raises. This allows us to report the results of both tasks for each fine-grained criterion and each high-level category.

We derived the criteria from four practitioner guides: two from the Google Engineering Practices Documentation~\citep{googlelookingfor,googlestandard}, one from the Microsoft ISE Engineering Fundamentals Playbook~\citep{msinclusion} and the Swimm code review checklist~\citep{swimmchecklist}. We introduced a criterion only when at least one guide contains a sentence that directly supports it, and we wrote each criterion as a reviewer question that an annotator answers for a single comment. For example, the Google guide asks reviewers to favor solving the current problem over speculative future needs~\citep{googlelookingfor}, which supports the criterion \textit{Avoid over-engineering} with the question ``Does the comment push back on speculative future-proofing in favor of solving current requirements?'' This process yields 14 criteria in five high-level categories (Table~\ref{tab:criteria}). Each comment receives the one criterion that matches its main request. When a comment raises several concerns, it receives the criterion of its main concern, and comments that fit no criterion are excluded.

To label comments at scale, we developed an LLM-based \textit{classifier}. Its input is the review comment, its context and the full taxonomy, including the name, category, reviewer question and supporting guide sentences of each criterion. Its output is one criterion, a confidence level (high, medium or low) and a one-sentence justification. Three design choices keep its output reliable. First, the prompt asks the model to classify by the reviewer's main intent rather than by surface words such as ``nit'' or ``suggest''. Second, before answering, the model compares two or three candidate criteria and completes a short verification checklist. Third, the pipeline discards any criterion that is not in the taxonomy and takes the criterion and category names from the taxonomy rather than from the model's output.

\subsection{Resolution commit linking}
\label{sec:linking}

Next, we linked each labeled comment to the commit that resolves it, for two reasons. The link provides evidence that the developer accepted the concern that the comment raises, and the linked changes form the ground-truth patch for review comment resolution.

The candidate commits of a comment are the commits of the same pull request made after the comment. These commits belong to the next review round or a later one, since developers sometimes resolve a comment only after further discussion. 
A commit counts as a resolution commit only if its diff makes the requested change. For each linked comment, we recorded its resolution commits and the files they change.

To find resolution commits at scale, we developed an LLM-based \textit{linker}. A deterministic step first selects the candidate commits. The linker's input is the pull request information (e.g., title and description), the review comment with its review round, file, line and fine-grained criterion (Section~\ref{sec:taxonomy}), and the candidate commits with their SHA, time stamp, author, message and diff. For an inline comment, only the diff of the commented file is included, and for a general comment, each file diff is shortened to at most 150 lines. Its output is the resolution status (resolved, partially resolved or not resolved), the linked commits and a short evidence statement. Three design choices keep its output reliable. First, the prompt requires concrete evidence in the diff rather than topic overlap, and it instructs the model to answer ``not resolved'' when the evidence is unclear. Second, the pipeline discards any returned commit that is not a candidate and any file that does not appear in the remaining diffs, so the linker cannot invent links. Third, because diffs are stored per review round rather than per commit, files are assigned to individual commits by matching the commit message and file path (e.g., test or documentation keywords), and files that cannot be assigned are marked as unconfirmed.

\subsection{Manual verification}
\label{sec:labeling}

We targeted a benchmark of 500 comments. At this size, manual verification remains feasible even though each comment must be traced to its resolution commit. We went through the extracted pull requests one at a time, examined all review comments of each and stopped once the benchmark reached 500 comments.

Our auto-annotation pipeline helps us identify eligible comments, label their criteria, and identify the resolution commits. To ensure the quality of the benchmark, we manually verified 500 comments of our LLM-based annotator in our data construction pipeline. For each review comment, we verified 1) whether it is eligible, i.e., actionable and reviewer-generated (EC1 and EC2), 2) whether its fine-grained criterion matches its main request, and 3) whether its linked commits and files resolve the requested change. The first two authors verified each output independently against the taxonomy and the history of the pull request, and they resolved every disagreement through discussion until they reached a consensus. Before discussion, their agreement measured by Cohen's kappa~\citep{cohen1960kappa} was 0.88 for eligibility, 0.70 for criterion labeling, and 0.78 for resolution commit linking.

Because a resolution commit may also contain changes unrelated to the comments, such as a fix for another issue in the same file, we manually removed such changes from every patch, so that each ground-truth patch contains only the changes that address the comments of its instance.

\subsection{Instance construction}
\label{sec:instances}

Finally, we grouped the verified comments into benchmark instances. We use one review round as one instance, because a review round is the unit in which code review happens, and it simulates the real code review scenario. The reviewer examines the code at one state and posts a set of comments on it, and the developer then revises the code to address these comments. Grouping by review round therefore keeps each comment together with the code it refers to and with the other comments raised on the same code, and it lets both tasks share the same instances. The 500 verified comments come from 349 review rounds, which form the 349 instances of \ourtool. Each instance supports both tasks as follows.

\textit{Review comment generation (Task A).} The input is the code at the head commit of the review round, which is the code that the reviewer saw, together with the pull request information available at that time. The ground truth is the set of verified comments posted in the review round, each labeled with its fine-grained criterion. The model is expected to raise the issues that these comments raise.

\textit{Review comment resolution (Task B).} The input is the verified comments of the review round together with the code at its head commit. The ground truth is the ground-truth patch, which contains the changes of the resolution commits linked to these comments, applied on top of the head commit. 

Because every comment keeps its own fine-grained criterion, an instance can contain comments of several criteria. We therefore compute the results of a fine-grained criterion only from the comments of that criterion within each instance, which allows us to report results for each fine-grained criterion and each high-level category (see more details in Section~\ref{sec:tasks}).

\subsection{Benchmark statistics}
\label{sec:statistics}

The benchmark contains 500 review comments from 240 pull requests in 10 repositories, which form 349 instances, one for each review round (Section~\ref{sec:instances}). Of the 500 benchmark comments, 368 are inline comments and 132 are general comments. %
Table~\ref{tab:rq1-repos} presents the pull requests, comments, and instances in each of the 10 repositories. Table~\ref{tab:benchmark-stats} presents the comments for each fine-grained criterion and high-level category. Each instance is one review round, so the 349 instances are unique. Note that an instance could have multiple high-level categories (e.g., one review round of Django pull request 16046 has one Correctness \& Behavior and one Testing \& Verification comment). We counted an instance under both categories.

\begin{table}[!htbp]
\centering
\scriptsize
\renewcommand{\arraystretch}{1}
\setlength{\tabcolsep}{3pt}
\resizebox{0.7\columnwidth}{!}{%
\begin{tabular}{|>{\scriptsize\raggedright\arraybackslash}p{3.6cm}|>{\scriptsize\raggedleft\arraybackslash}p{2.3cm}|>{\scriptsize\raggedleft\arraybackslash}p{1.7cm}|>{\scriptsize\raggedleft\arraybackslash}p{1.7cm}|}
\hline
\rowcolor{gray!20}
\textbf{Repository} & \textbf{Pull Requests} & \textbf{Comments} & \textbf{Instances} \\
\hline
scikit-learn/scikit-learn & 61 & 165 & 112 \\ \hline
\rowcolor{gray!10}
sympy/sympy & 62 & 120 & 87 \\ \hline
matplotlib/matplotlib & 27 & 61 & 38 \\ \hline
\rowcolor{gray!10}
astropy/astropy & 25 & 39 & 29 \\ \hline
pydata/xarray & 22 & 35 & 30 \\ \hline
\rowcolor{gray!10}
pytest-dev/pytest & 12 & 35 & 18 \\ \hline
django/django & 7 & 15 & 8 \\ \hline
\rowcolor{gray!10}
pylint-dev/pylint & 12 & 13 & 13 \\ \hline
sphinx-doc/sphinx & 8 & 10 & 9 \\ \hline
\rowcolor{gray!10}
psf/requests & 4 & 7 & 5 \\ \hline
\textbf{Total} & \textbf{240} & \textbf{500} & \textbf{349} \\ \hline
\end{tabular}
}
\caption{Number of pull requests, benchmark comments and instances per repository. }
\label{tab:rq1-repos}
\end{table}

\begin{table}[!htbp]
\centering
\scriptsize
\renewcommand{\arraystretch}{1}
\setlength{\tabcolsep}{3pt}
\resizebox{\columnwidth}{!}{%
\begin{tabular}{|>{\scriptsize\raggedright\arraybackslash}p{3.6cm}|>{\scriptsize\raggedright\arraybackslash}p{5.4cm}|>{\scriptsize\raggedleft\arraybackslash}p{1.8cm}|>{\scriptsize\raggedleft\arraybackslash}p{1.8cm}|}
\hline
\rowcolor{gray!20}
 & & \multicolumn{2}{c|}{\textbf{Comments}} \\ \cline{3-4}
\rowcolor{gray!20}
\multirow{-2}{=}{\centering\textbf{High-Level Category}} & \multirow{-2}{=}{\centering\textbf{Fine-Grained Review Criterion}} & \multicolumn{1}{>{\scriptsize\centering\arraybackslash}p{1.8cm}|}{\textbf{Fine-Grained Criterion}} & \multicolumn{1}{>{\scriptsize\centering\arraybackslash}p{1.8cm}|}{\textbf{High-Level Category}} \\
\hline
Design \& Architecture & Design focus & 14 & 14 \\ \hline
\rowcolor{gray!10}
 & Functionality \& requirements & 115 & \\ \cline{2-3}
\rowcolor{gray!10}
\multirow{-2}{=}{Correctness \& Behavior} & Edge cases \& failure scenarios & 18 & \multirow{-2}{=}{\raggedleft 133} \\ \hline
 & Complexity as understandability risk & 31 & \\ \cline{2-3}
 & Avoid over-engineering & 7 & \\ \cline{2-3}
 & Naming clarity & 25 & \\ \cline{2-3}
 & Comments explain ``why'' & 25 & \\ \cline{2-3}
 & Coding standards / style guide grounded & 46 & \\ \cline{2-3}
\multirow{-6}{=}{Readability, Maintainability \& Standards} & Documentation requested/updated when needed & 101 & \multirow{-6}{=}{\raggedleft 235} \\ \hline
\rowcolor{gray!10}
 & Ask for appropriate tests & 53 & \\ \cline{2-3}
\rowcolor{gray!10}
\multirow{-2}{=}{Testing \& Verification} & Test validity (not just presence) & 42 & \multirow{-2}{=}{\raggedleft 95} \\ \hline
 & Performance \& efficiency awareness & 13 & \\ \cline{2-3}
 & Error handling \& logging & 7 & \\ \cline{2-3}
\multirow{-3}{=}{Risk \& Non-Functional} & Dependencies \& reuse & 3 & \multirow{-3}{=}{\raggedleft 23} \\ \hline
\multicolumn{2}{|r|}{\textbf{Total}} & \textbf{500} & \textbf{500} \\ \hline
\end{tabular}
}
\caption{Number of benchmark comments per fine-grained review criterion and high-level category.}
\label{tab:benchmark-stats}
\end{table}

\subsection{Accuracy of the annotation pipeline}
\label{sec:pipeline-accuracy}

We compare each agent with the manual labels of the 500 benchmark comments. The screener outputs a binary decision (i.e., actionable or not). We report only the accuracy of the screener. A classifier decision is correct when the predicted fine-grained criterion matches the manually verified one. A linker decision is correct when the comment is marked as resolved or partially resolved and at least one predicted commit is among the manually verified commits. For the classifier and linker, we also report precision, recall, and F1. Our pipeline uses GPT-5.6 Luna as the base LLM for all three agents, because it offers strong performance at a low cost.

Table~\ref{tab:rq2-pipeline} presents the overall results of the three LLM-based annotators (i.e., actionability screener, fine-grained criterion classifier, and resolution commit linker). Overall, the three annotators achieve high accuracy.  
The screener marks 498 of the 500 comments as actionable (99.6\%). The two comments that it rejected were kept after manual verification.The classifier assigns the manual fine-grained criterion to 454 comments (90.8\%), with a macro-averaged precision of 0.910 and recall of 0.839. The linker finds a correct resolution commit for 452 comments (90.4\%), with a precision of 0.932. The screener therefore almost never rejects a valid review comment, and the classifier and the linker are each correct for most of the comments.

\begin{table}[!htbp]
\centering
\scriptsize
\renewcommand{\arraystretch}{1}
\setlength{\tabcolsep}{3pt}
\resizebox{\columnwidth}{!}{%
\begin{tabular}{|>{\scriptsize\raggedright\arraybackslash}p{4.0cm}|>{\scriptsize\raggedleft\arraybackslash}p{1.8cm}|>{\scriptsize\raggedleft\arraybackslash}p{1.8cm}|>{\scriptsize\raggedleft\arraybackslash}p{1.8cm}|>{\scriptsize\raggedleft\arraybackslash}p{1.8cm}|}
\hline
\rowcolor{gray!20}
\textbf{Pipeline Stage} & \textbf{Accuracy} & \textbf{Precision} & \textbf{Recall} & \textbf{F1} \\
\hline
Actionability screener & 0.996 (498/500) & n/a & n/a & n/a \\ \hline
Fine-grained criterion classifier & 0.908 (454/500) & 0.910 & 0.839 & 0.859 \\ \hline
\rowcolor{gray!10}
Resolution commit linker & 0.904 (452/500) & 0.932 & 0.904 & 0.918 \\ \hline
\end{tabular}
}
\caption{The performance of the three annotators in our pipeline. The precision, recall and F1 of the classifier are macro-averaged over the fine-grained criteria.}
\label{tab:rq2-pipeline}
\end{table}

Table~\ref{tab:rq2-criteria} shows that the classification accuracy differs considerably across the fine-grained criteria. Eight fine-grained criteria reach an accuracy of at least 0.92, namely Naming clarity (1.000), Error handling \& logging (1.000), Ask for appropriate tests (0.981), Comments explain ``why'' (0.960), Documentation requested/updated when needed (0.960), Coding standards / style guide grounded (0.935), Performance \& efficiency awareness (0.923) and Functionality \& requirements (0.922). Together, they cover 385 of the 500 comments, and the classifier is correct for 366 of them (95.1\%). Complexity as understandability risk (0.871) and Design focus (0.857) reach a medium accuracy, with 39 of 45 comments correct (86.7\%). The accuracy is clearly lower for Test validity (not just presence) (0.762), Edge cases \& failure scenarios (0.667), Avoid over-engineering (0.571) and Dependencies \& reuse (0.333), with 49 of 70 comments correct (70.0\%). \textbf{The classifier is therefore highly accurate for the fine-grained criteria that cover most benchmark comments, and its errors concentrate in four fine-grained criteria, three of which have fewer than 20 comments.}

\begin{table}[!htbp]
\centering
\scriptsize
\renewcommand{\arraystretch}{1}
\setlength{\tabcolsep}{3pt}
\resizebox{\columnwidth}{!}{%
\begin{tabular}{|>{\scriptsize\raggedright\arraybackslash}p{3.0cm}|>{\scriptsize\raggedright\arraybackslash}p{4.4cm}|>{\scriptsize\raggedleft\arraybackslash}p{1.8cm}|>{\scriptsize\raggedleft\arraybackslash}p{2.4cm}|>{\scriptsize\raggedleft\arraybackslash}p{2.0cm}|}
\hline
\rowcolor{gray!20}
\textbf{High-Level Category} & \textbf{Fine-Grained Criterion} & \textbf{Comments} & \textbf{Classifier Accuracy} & \textbf{Linker Accuracy} \\
\hline
Design \& Architecture & Design focus & 14 & 0.857 & 0.929 \\ \hline
\rowcolor{gray!10}
 & Functionality \& requirements & 115 & 0.922 & 0.904 \\ \cline{2-5}
\rowcolor{gray!10}
\multirow{-2}{=}{Correctness \& Behavior} & Edge cases \& failure scenarios & 18 & 0.667 & 0.778 \\ \hline
 & Complexity as understandability risk & 31 & 0.871 & 0.968 \\ \cline{2-5}
 & Avoid over-engineering & 7 & 0.571 & 0.857 \\ \cline{2-5}
 & Naming clarity & 25 & 1.000 & 0.960 \\ \cline{2-5}
 & Comments explain ``why'' & 25 & 0.960 & 0.960 \\ \cline{2-5}
 & Coding standards / style guide grounded & 46 & 0.935 & 0.957 \\ \cline{2-5}
\multirow{-6}{=}{Readability, Maintainability \& Standards} & Documentation requested/updated when needed & 101 & 0.960 & 0.861 \\ \hline
\rowcolor{gray!10}
 & Ask for appropriate tests & 53 & 0.981 & 0.925 \\ \cline{2-5}
\rowcolor{gray!10}
\multirow{-2}{=}{Testing \& Verification} & Test validity (not just presence) & 42 & 0.762 & 0.881 \\ \hline
 & Performance \& efficiency awareness & 13 & 0.923 & 0.923 \\ \cline{2-5}
 & Error handling \& logging & 7 & 1.000 & 0.857 \\ \cline{2-5}
\multirow{-3}{=}{Risk \& Non-Functional} & Dependencies \& reuse & 3 & 0.333 & 0.667 \\ \hline
\multicolumn{2}{|r|}{\textbf{All}} & \textbf{500} & \textbf{0.908} & \textbf{0.904} \\ \hline
\end{tabular}
}
\caption{The accuracy of fine-grained criterion classifier and resolution commit linker per fine-grained criterion.}
\label{tab:rq2-criteria}
\end{table}

\section{Benchmark Tasks and their Evaluation}
\label{sec:tasks}

\subsection{Review Comment Generation (Task A)}
\label{sec:task-a}

Task A tests whether a model, acting as the reviewer, can find by itself the issues that a human reviewer raised (Section~\ref{sec:instances} defines its input and ground truth).

\subsubsection{Review procedure}
For each instance, the model under evaluation, either an LLM or an LLM-based agent, works in a copy of the repository at the head commit of the review round. It can read and search the code before writing its review. It writes at most 10 review comments. Each comment contains the comment text and either a file path and a line number, or neither for a general comment on the pull request. If a comment refers to a file or line that does not exist, the model is asked to correct it. 

\subsubsection{Evaluation: issue-level judge}
\label{sec:issue-judge}

We evaluate Task A by checking whether the generated review raises the same issues as the human reviewer in the review round. Text similarity is not suited to this question, because two reviewers can point out the same problem in different words, at slightly different lines and with different suggested fixes~\cite{LP31,naik2025crscore}.
We therefore compare issues rather than comments, using an LLM judge in two stages~\citep{llmasjudge}, following SWR-Bench, which uses a similar issue-level check that asks whether the issues of a structured ground truth are covered by the generated review~\citep{LP19}.

\noindent\textbf{Stage 1: identifying the reviewer issues.} For each instance, the judge first turns the ground-truth comments into a list of distinct reviewer issues. It reads the comments in the order in which they were posted, together with the pull request title, the code around each inline comment at the head commit and the earlier discussion of the pull request, which it uses only to resolve references inside a comment. Each issue is stated in one or two sentences that say what is wrong or missing, where it is and what should change. Comments that raise the same issue are merged, but only when they share the same fine-grained criterion, and a comment is split only when it asks for clearly independent things. Each issue therefore inherits the criterion of its source comments. The judge must not add issues that the reviewer did not raise, and every ground-truth comment must be covered by at least one issue. A list that breaks these rules or is malformed is returned to the judge for correction. %

For example, Table~\ref{tab:issue-example} shows the review comment of one sympy/sympy instance (pull request 13364, review round 1) as the reviewer posted it, and the reviewer issue that the judge creates from it.

\begin{table}[!htbp]
\centering
\scriptsize
\renewcommand{\arraystretch}{1}
\setlength{\tabcolsep}{3pt}
\resizebox{\columnwidth}{!}{%
\begin{tabular}{|>{\scriptsize\raggedright\arraybackslash}p{6.2cm}|>{\scriptsize\raggedright\arraybackslash}p{6.2cm}|}
\hline
\rowcolor{gray!20}
\textbf{Review comment (posted by the reviewer)} & \textbf{Reviewer issue (created by the judge)} \\
\hline
Perhaps this could be something like \texttt{\_pow} as it is a private name. (Three underscores feels excessive:) & R1: The method name \texttt{\_\_\_pow\_\_} uses an excessive and unconventional number of underscores for a private helper; rename it to something like \texttt{\_pow}. \\ \hline
\end{tabular}
}
\caption{Example of Review comment and reviewer issue}
\label{tab:issue-example}
\end{table}

\noindent\textbf{Stage 2: issue-wise evaluation with LLM-as-a-judge.} The judge receives the reviewer issues, each with the original comments of the reviewer, and the generated review comments, each with its location, summary and nearby code. For every reviewer issue, the judge decides whether at least one generated comment points to the same problem in the same code or behavior, so that a developer acting on the generated comment would address the reviewer's issue. For each issue, the judge returns its decision, the matching generated comments and a one-sentence reason. 

\noindent\textbf{Elimination from order bias.} LLM judges can favor items because of where they appear in the input~\citep{judgepositionbias}. We therefore run stage two three times, with the original order of the issues and the generated comments, with both orders reversed, and with a shuffled order. An issue counts as raised when at least two of the three runs say so, following majority voting over repeated samples~\citep{selfconsistency}.

\noindent\textbf{Verdict.} Each instance receives one verdict: \textit{Correct} if every reviewer issue of the review round has been raised, \textit{Partially correct} if some but not all have been raised, and \textit{Incorrect} if none has been raised, so that a review without comments is Incorrect. 

\subsection{Evaluation metrics}

\noindent\textbf{Instance-level Metrics.} We report three metrics, each computed per instance and averaged over the $N$ instances. For instance $i$, let $G_i$ be the set of reviewer issues (ground truth), $P_i$ the set of comments generated by the model, $\hat{G}_i \subseteq G_i$ the reviewer issues raised by at least one generated comment, and $\hat{P}_i \subseteq P_i$ the generated comments that match at least one reviewer issue.
\textbf{Fully Correct Rate (CorrectRate)} is the percentage of instances judged Correct, i.e., instances in which the model raises every reviewer issue:
\begin{equation}
\text{CorrectRate} = \frac{1}{N} \sum_{i=1}^{N} \mathbb{1}\left[\hat{G}_i = G_i\right],
\end{equation}
where $\mathbb{1}[\cdot]$ is 1 if the condition holds and 0 otherwise.

\noindent\textbf{Recall} and \textbf{precision} measure how many of the reviewer's issues the model raises and how many of the model's comments contain a reviewer issue:
\begin{equation}
\text{Recall} = \frac{1}{N} \sum_{i=1}^{N} \frac{|\hat{G}_i|}{|G_i|},
\end{equation}
\begin{equation}
\text{Precision} = \frac{1}{N} \sum_{i=1}^{N} \frac{|\hat{P}_i|}{|P_i|}.
\end{equation}
When the model generates no comment for an instance, we set its precision and recall to 0, since the review fails to address any reviewer issue.

\noindent\textbf{Per-criterion metrics.} 
To measure a model's ability for each kind of review concern (criteria in Table~\ref{tab:criteria}), we compute the metrics for each fine-grained criterion $C$ over the instances whose ground truth contains at least one issue of $C$. Let $\mathcal{I}_C$ be the set of these instances and $N_C = |\mathcal{I}_C|$. For an instance $i \in \mathcal{I}_C$, let $G_i^C \subseteq G_i$ be the reviewer issues of $C$, $\hat{G}_i^C \subseteq G_i^C$ the issues of $C$ raised by at least one generated comment, $\hat{P}_i^C \subseteq P_i$ the generated comments that match an issue of $C$ (true positives) and $U_i \subseteq P_i$ the generated comments that match no reviewer issue (false positives). A generated comment that matches only issues of other criteria is ignored for $C$, because it correctly raises a different concern and should not affect the evaluation of $C$. The per-criterion metrics are
\begin{equation}
\text{CorrectRate}_C = \frac{1}{N_C} \sum_{i \in \mathcal{I}_C} \mathbb{1}\left[\hat{G}_i^C = G_i^C\right],
\end{equation}
\begin{equation}
\text{Recall}_C = \frac{1}{N_C} \sum_{i \in \mathcal{I}_C} \frac{|\hat{G}_i^C|}{|G_i^C|},
\end{equation}
\begin{equation}
\text{Precision}_C = \frac{1}{N_C} \sum_{i \in \mathcal{I}_C} \frac{|\hat{P}_i^C|}{|\hat{P}_i^C| + |U_i|}.
\end{equation}
When $|\hat{P}_i^C| + |U_i| = 0$, the precision of $C$ for instance $i$ is set to 0. A comment that matches issues of several criteria is a true positive for each of them, and an unmatched comment is a false positive for every criterion in the ground truth of its instance.

For example, suppose that an instance has reviewer issues $R_1$ of criterion $C_1$ and $R_2$ of criterion $C_2$, and the model writes $A_1$, which matches $R_1$, and $A_3$, which matches no issue. For $C_1$, the CorrectRate is 1, the recall is 1/1 and the precision is 1/2. For $C_2$, $A_1$ is ignored, so the CorrectRate is 0, the recall is 0/1 and the precision is 0/1. We obtain the metrics of each high-level category in the same way, using the issues of all its criteria.

\subsection{Review Comment Resolution (Task B)}
\label{sec:task-b}

Task B tests whether a model, acting as the developer, can resolve the issues once the reviewer has found them (Section~\ref{sec:instances} defines its input and ground truth). %

\subsubsection{Resolution procedure}
As in Task A, the model under evaluation, either an LLM or an LLM-based agent, works in a copy of the repository at the head commit of the review round. It receives the comments that the human reviewer posted in this round, i.e., the verified comments of the instance. For each comment, the model locates the code to which the comment refers and edits the affected files in this copy to address the comment. When it has finished, it submits its edits. If the edits leave the code unchanged or introduce a syntax error, the model is asked to correct them. The candidate patch is the difference between the edited code and the code at the head commit.

\subsubsection{Evaluation: Review-Requirement Satisfaction Judge (RRSJ)}
\label{sec:rrsj}

We introduce RRSJ, an LLM-as-a-Judge~\citep{llmasjudge} that checks whether a candidate patch satisfies what the reviewer asked for. Similar to Task A, it has two stages.

\noindent\textbf{Stage 1: Requirement checklist.} For each instance, an LLM turns the review comments into a short list of yes/no requirements that can be checked by reading the candidate patch. In addition to the review comments, the LLM receives the ground-truth patch of the instance, which shows how the developer has addressed the comments and helps the LLM to interpret short or ambiguous comments. Each requirement is tagged with the comments from which it is derived, and every comment must be covered by at least one requirement. Because each comment has a criterion label, each requirement can also be linked to the criterion of its comments. The requirements describe the outcome that the reviewer asked for, not a particular implementation, so that a different but valid fix can still satisfy them. To check the validity of the checklists, we apply each checklist to the ground-truth patch of its instance to verify that the developer fix satisfies it completely.

For example, Table~\ref{tab:rrsj-example} shows the two review comments of one astropy/astropy instance (pull request 12907, review round 1) and the checklist requirement that the LLM creates from each of them, R1 and R2. A polite, tentative or vague comment is still treated as a request, for which the checklist model writes the minimum requirement that the comment directly supports.
The checklist model also receives the conversation comments of the review round that were posted before the review comments of the instance. It uses them only to resolve references inside a review comment if it is vague and never to add a requirement. The checklist is fixed before the candidate patch is judged.

\noindent\textbf{Stage 2: Requirement-level judging.} The judge receives the review comments, the checklist, the candidate patch, the code at the head commit around the changed and commented lines, and the ground-truth patch as one possible solution. For every requirement, it returns whether the requirement is satisfied, together with evidence from the candidate patch. A requirement counts as satisfied only when the candidate patch gives concrete evidence for it. The judge also decides whether the patch makes a destructive change, i.e., a change that meets a requirement only in appearance, such as removing or weakening unrelated tests, deleting validation or error handling outside the request, replacing working code with a stub or disabling a check. A removal that the reviewer explicitly requested is not destructive. An incomplete or malformed answer, for example invalid JSON, is returned to the judge for correction, and an answer that stays invalid is recorded as a judge error. 

\noindent\textbf{Repeated judging and final verdict.} Because LLM judgments can vary between runs, the judge is run three times ($k = 3$) on each instance with different seeds, and each run judges every requirement. The final decision for each requirement is a majority vote over the three runs: for example, 3/3 means that all runs say satisfied and 1/3 that the majority says not satisfied. The decision on a destructive change is also a majority vote.
A comment is \textit{Resolved} when all of its requirements are satisfied and the patch makes no destructive change. Otherwise, it is Unresolved. An instance is Correct only when all of its comments are resolved.An empty candidate patch is Incorrect without being judged.

\subsubsection{Evaluation metrics}

\noindent\textbf{Instance-level metrics} 
For instance $i$, let $Q_i$ be its requirement checklist and $\hat{Q}_i \subseteq Q_i$ the requirements judged satisfied by majority vote. The Requirement Satisfaction Rate (RSR) of the instance is the fraction of its requirements that the candidate patch satisfies and can be calculated by $\text{RSR}_i = \frac{|\hat{Q}_i|}{|Q_i|}$. An instance is \textit{Correct} when the patch satisfies all of its requirements and makes no destructive change where $\text{RSR}_i = 1$. Over the $N$ instances, we report the \textbf{fully correct rate (CorrectRate)} and the\textbf{ Mean RSR (MeanRSR)}:

\begin{equation}
\text{CorrectRate} = \frac{1}{N} \sum_{i=1}^{N} \mathbb{1}\left[\text{RSR}_i = 1 \wedge \neg D_i\right]
\end{equation}
\begin{equation}
\text{MeanRSR} = \frac{1}{N} \sum_{i=1}^{N} \text{RSR}_i
\end{equation}
where $D_i$ indicates that the judge has found a destructive change in the candidate patch of instance $i$. An empty candidate patch and a candidate patch longer than 120,000 characters are not judged and receive an RSR of 0. The correct rate is the main metric of Task B, and the mean RSR shows how much of the reviewer's request a patch satisfies when it is not fully correct.

In the example instance, the candidate patch of GPT-5.6 Luna adds the test case \texttt{cm9} for \texttt{rot \& sh1 \& sh2} and the test case \texttt{cm10} for \texttt{(rot \& sh1) \& sh2}, and it adds a changelog entry. All three runs judged R1 and R2 as satisfied (Table~\ref{tab:rrsj-example}), and no destructive change was found, so the instance has an RSR of 1.00 and is Correct.

\begin{table}[!htbp]
\centering
\scriptsize
\renewcommand{\arraystretch}{1}
\setlength{\tabcolsep}{3pt}
\resizebox{\columnwidth}{!}{%
\begin{tabular}{|>{\scriptsize\raggedright\arraybackslash}p{4.6cm}|>{\scriptsize\raggedright\arraybackslash}p{3.6cm}|>{\scriptsize\raggedright\arraybackslash}p{1.2cm}|>{\scriptsize\raggedright\arraybackslash}p{1.2cm}|>{\scriptsize\raggedright\arraybackslash}p{1.2cm}|>{\scriptsize\raggedright\arraybackslash}p{1.5cm}|}
\hline
\rowcolor{gray!20}
\textbf{Review comment (posted by the reviewer)} & \textbf{Checklist requirement (created by the LLM)} & \textbf{Seed 42} & \textbf{Seed 43} & \textbf{Seed 44} & \textbf{Final (Votes)} \\
\hline
Since was a previously undetected problem could we add a few more test cases for other model combinations. Such as \newline \texttt{rot \& sh1 \& sh2} \newline \texttt{(rot \& sh1) \& sh2} & R1: Add test coverage for separability of both \texttt{rot \& sh1 \& sh2} and \texttt{(rot \& sh1) \& sh2} model combinations. & Satisfied & Satisfied & Satisfied & Satisfied (3/3) \\ \hline
Also please add a changelog. & R2: Add a changelog entry for the fix. & Satisfied & Satisfied & Satisfied & Satisfied (3/3) \\ \hline
\end{tabular}
}
\caption{Review comments, checklist requirements and RRSJ judgments of an example instance (astropy/astropy, pull request 12907, review round 1) for the candidate patch of GPT-5.6 Luna.}
\label{tab:rrsj-example}
\end{table}

\noindent\textbf{Per-criterion metrics} 
As in Task A, we compute the metrics for each fine-grained criterion $C$ over the set $\mathcal{I}_C$ of instances whose ground truth contains at least one comment of $C$, with $N_C = |\mathcal{I}_C|$. Because each requirement is tagged with the review comment from which it is derived, each requirement inherits the criterion of that comment. For an instance $i \in \mathcal{I}_C$, let $Q_i^C \subseteq Q_i$ be the requirements of $C$ and $\hat{Q}_i^C \subseteq Q_i^C$ those that are satisfied. Similar to how we calcuate per-criteria metrics for Task A, requirements of other criteria are excluded, so that the evaluation of $C$ is not affected by how well the patch addresses other concerns in the same instance:
\begin{equation}
\text{RSR}_i^C = \frac{|\hat{Q}_i^C|}{|Q_i^C|}
\end{equation}
\begin{equation}
\text{CorrectRate}_C = \frac{1}{N_C} \sum_{i \in \mathcal{I}_C} \mathbb{1}\left[\text{RSR}_i^C = 1 \wedge \neg D_i\right]
\end{equation}
\begin{equation}
\text{MeanRSR}_C = \frac{1}{N_C} \sum_{i \in \mathcal{I}_C} \text{RSR}_i^C
\end{equation}
A destructive change applies to the whole patch, so it makes the instance incorrect for every criterion in its ground truth. For example, suppose that an instance has a comment of criterion $C_1$ that yields requirements $Q_1$ and $Q_2$ and a comment of criterion $C_2$ that yields requirement $Q_3$, and that the candidate patch satisfies $Q_1$ and $Q_2$ but not $Q_3$. The instance has an RSR of 2/3 and is not Correct. For $C_1$, $Q_3$ is excluded, so its RSR is 2/2 and the instance counts as correct for $C_1$. For $C_2$, $Q_1$ and $Q_2$ are excluded, so its RSR is 0/1 and the instance counts as incorrect for $C_2$. We obtain the metrics of each high-level category in the same way, using the requirements of all its criteria.

\section{Study Design}
\label{sec:setup}

\subsection{Research Questions}
\label{sec:rqs}

We use \ourtool to evaluate LLMs on both sides of code review, i.e., writing review comments as the reviewer and changing the code as the developer. Our study answers the following three research questions.

\begin{itemize}
    \item \textbf{RQ1: To what extent can LLMs identify the issues raised by human reviewers in review comment generation (Task A)?}

    This RQ examines whether the review comments that an LLM writes on a code change raise the same issues as the comments of the human reviewer. It also examines how this ability differs across the fine-grained criteria and the high-level categories.

    \item \textbf{RQ2: To what extent can LLMs resolve the comments of human reviewers in review comment resolution (Task B)?}

    This RQ examines whether the code changes that an LLM makes in response to the reviewer's comments meet the requirements stated in these comments. It also examines how this ability differs across the fine-grained criteria and the high-level categories.

    \item \textbf{RQ3: What are the main reasons for the failures of LLMs in review comment generation and review comment resolution?}

    This RQ analyzes a sample of the failed instances of each model in both tasks. It characterizes how the models miss the reviewer's issues and how their candidate patches fail to meet the requirements of the review comments.
\end{itemize}

\subsection{Experimental Setup}
\label{sec:experimental-setup}

\noindent\textbf{Models and Scaffold.} Table~\ref{tab:models} lists the models used in this study and the role of each one. GPT-5.6 Luna, Qwen3-Coder-30B-A3B and Qwen3.5-9B served as generators, i.e., the models whose outputs we evaluated, and we ran every generator on both tasks, review comment generation (Task~A) and review comment resolution (Task~B). We accessed GPT-5.6 Luna through the OpenAI API and ran the two Qwen models locally with vLLM. As the scaffold, we used mini-SWE-agent (version 2.4.6)~\citep{minisweagent}. %

\noindent\textbf{LLM Judge.} We used GPT-6 Luna as the judge in both tasks: as the issue-level judge in Task~A and as the RRSJ judge in Task~B. We chose it for two reasons. First, it is more recent and more capable than all evaluated models, which supports reliable judgments of whether a generated comment raises a reviewer issue or a patch meets a review requirement. Second, it is not one of the evaluated models, so no model judged its own output, which avoids the self-preference bias of LLM judges~\citep{selfpreference}. In both tasks, GPT-6 Luna used medium reasoning effort and its default temperature of 1. We fixed the random seed of every judge run. %

\noindent\textbf{Common judging references.} In review comment generation (Task~A), the reviewer issues are derived once, and all three generators are judged against these same issues. In review comment resolution (Task~B), GPT-6 Luna derives the requirement checklists once, and all three generators are judged against these same checklists. It also judges the candidate patches of all three generators in the same way.

\noindent\textbf{Run limits.} Each run in both tasks can take at most one hour and make at most 250 model calls. Only 11 runs have stopped because they have reached the limit on model calls. All of these runs are runs of Qwen3.5-9B (3 in review comment generation (Task~A) and 8 in Task~B). The runs of GPT-5.6 Luna also have a cost limit, but no run has reached it. GPT-5.6 Luna uses reasoning effort high in review comment generation (Task~A) and medium in review comment resolution (Task~B). All other settings follow the configuration file of each model.

\begin{table}[!htbp]
\centering
\scriptsize
\renewcommand{\arraystretch}{1}
\setlength{\tabcolsep}{3pt}
\resizebox{\columnwidth}{!}{%
\begin{tabular}{|l|l|l|}
\hline
\rowcolor{gray!20}
\textbf{Model} & \textbf{Model Identifier} & \textbf{Role in This Study} \\
\hline
GPT-5.6 Luna & openai/gpt-5.6-luna & Generator in review comment generation (Task~A) \\
 & & Generator in review comment resolution (Task~B) \\
 \hline
\rowcolor{gray!10}
Qwen3-Coder-30B-A3B & Qwen/Qwen3-Coder-30B-A3B-Instruct & Generator in review comment generation (Task~A) \\
\rowcolor{gray!10}
 & & Generator in review comment resolution (Task~B) \\ \hline
Qwen3.5-9B & Qwen/Qwen3.5-9B & Generator in review comment generation (Task~A) \\
 & & Generator in review comment resolution (Task~B) \\ \hline
\rowcolor{gray!10}
GPT-6 Luna & openai/gpt-6-luna & Issue-level judge in review comment generation (Task~A) \\
\rowcolor{gray!10}
 & & RRSJ judge in review comment resolution (Task~B) \\ \hline
\end{tabular}
}
\caption{Models used in this study.}
\label{tab:models}
\end{table}

\section{Results}
\label{sec:results}

\subsection{RQ1: Review Comment Generation (Task A)}
\label{sec:results-task-a}

\noindent\textbf{Overall results.} \textbf{\textit{GPT-5.6 Luna clearly outperforms both Qwen models. However, it still misses about half of the reviewer issues, with a recall of 52.2\%.}} Table~\ref{tab:task-a} shows the overall results of review comment generation (Task A).  It raises every reviewer issue in 160 of the 349 instances, a CorrectRate of 45.8\%, compared with 25.8\% for Qwen3-Coder-30B-A3B and 26.4\% for Qwen3.5-9B. It also achieves the highest recall (52.2\%) and precision (30.0\%), which are about 22 to 24 and 13 to 17 percentage points higher than those of the Qwen models. Nevertheless, even the strongest model GPT-5.6 Luna still misses about half of the reviewer issues, with a recall of 52.2\%.

\begin{table}[!htbp]
\centering
\scriptsize
\renewcommand{\arraystretch}{1}
\resizebox{\columnwidth}{!}{%
\begin{tabular}{|>{\scriptsize\raggedright\arraybackslash}p{5.2cm}|>{\scriptsize\raggedleft\arraybackslash}p{2.2cm}|>{\scriptsize\raggedleft\arraybackslash}p{2.2cm}|>{\scriptsize\raggedleft\arraybackslash}p{2.2cm}|}
\hline
\rowcolor{gray!20}
\textbf{Measure} & \textbf{GPT-5.6 Luna} & \textbf{Qwen3-Coder-30B-A3B} & \textbf{Qwen3.5-9B} \\
\hline
Correct instances & \textbf{160} & 90 & 92 \\ \hline
Partially correct instances & \textbf{48} & 23 & 31 \\ \hline
CorrectRate & \textbf{45.8\%} & 25.8\% & 26.4\% \\ \hline
Recall & \textbf{52.2\%} & 28.6\% & 30.3\% \\ \hline
Precision & \textbf{30.0\%} & 17.2\% & 13.4\% \\ \hline
\end{tabular}
}
\caption{Overall results of review comment generation (Task A) over the 349 instances. The best result for each measure is in bold.}
\label{tab:task-a}
\end{table}

\begin{figure}[!htbp]
\centering
\includegraphics[width=\columnwidth]{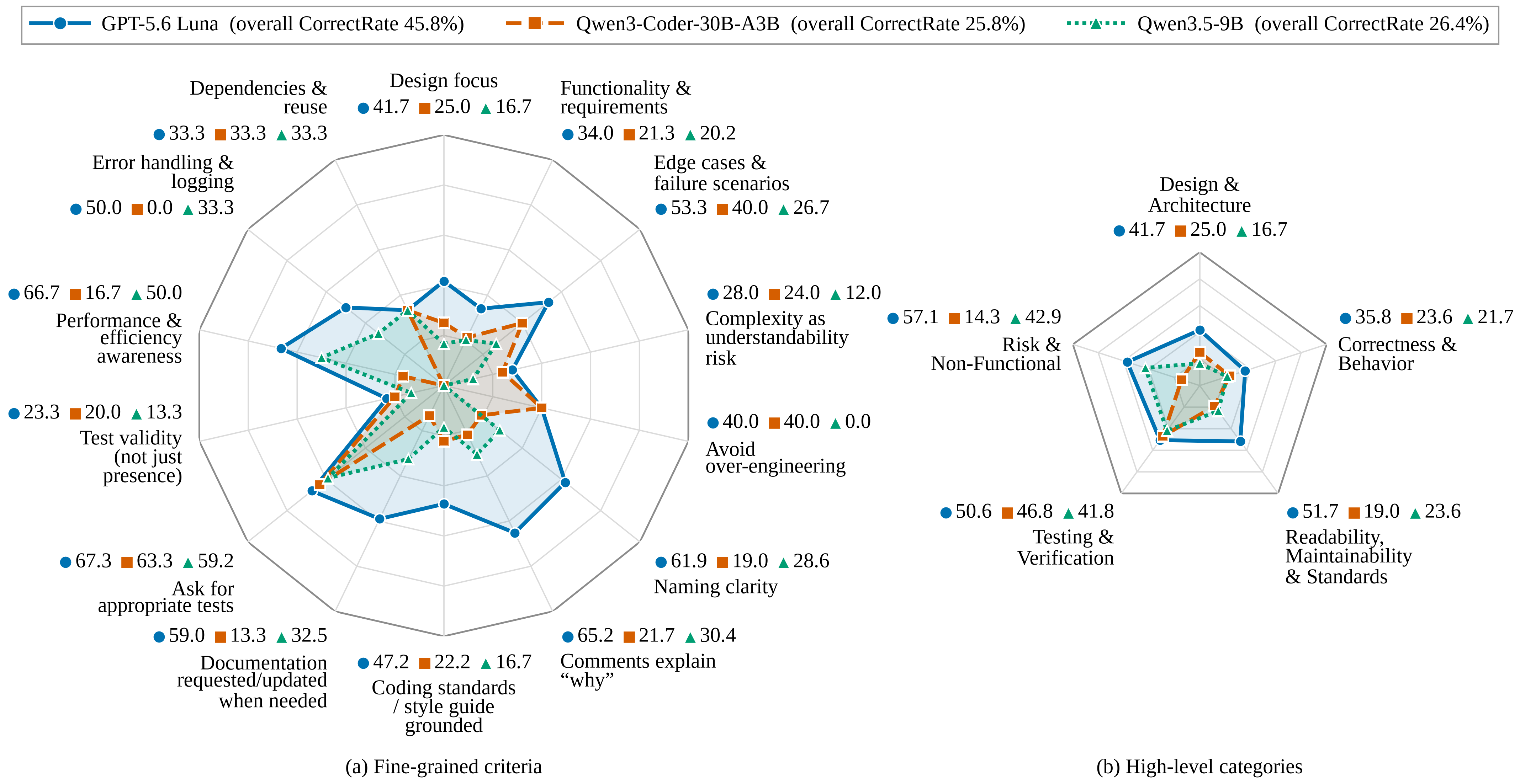}
\caption{CorrectRate in review comment generation (Task A) per fine-grained criterion and per high-level category.}
\label{fig:task-a-accuracy}
\end{figure}

\begin{figure}[!htbp]
\centering
\includegraphics[width=\columnwidth]{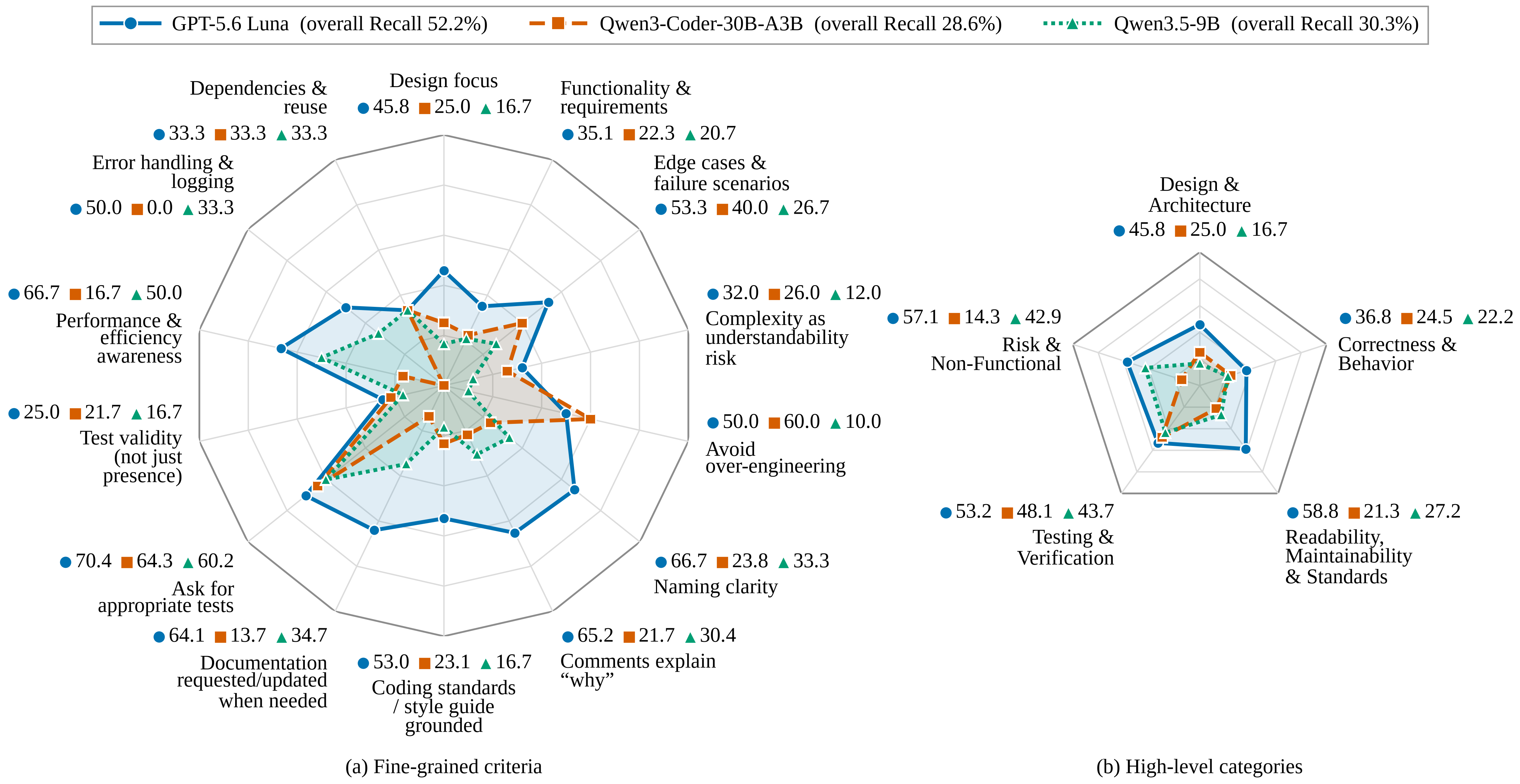}
\caption{Recall in review comment generation (Task A) per fine-grained criterion and per high-level category.}
\label{fig:task-a-recall}
\end{figure}

\noindent\textbf{Results per criterion and category.} Figures~\ref{fig:task-a-accuracy} and~\ref{fig:task-a-recall} show the CorrectRate and recall of each model for each fine-grained criterion and high-level category. The two metrics lead to the same findings, because CorrectRate is the percentage of instances with a recall of 1. Recall is therefore always equal to or higher than CorrectRate, and the two metrics rank the models in the same way for all criteria except avoid over-engineering. We therefore discuss CorrectRate below.

\textit{\textbf{GPT-5.6 Luna leads on almost every criterion.}} GPT-5.6 Luna has the highest CorrectRate on 12 of the 14 criteria and in all five categories. The gap is largest for Readability, Maintainability \& Standards (51.7\% vs.\ 19.0\% and 23.6\%), in particular for naming clarity (61.9\% vs.\ 19.0\% and 28.6\%), comments that explain ``why'' (65.2\% vs.\ 21.7\% and 30.4\%) and documentation (59.0\% vs.\ 13.3\% and 32.5\%). The exceptions are avoid over-engineering, where Qwen3-Coder-30B-A3B ties GPT-5.6 Luna (40.0\%), and dependencies \& reuse, where all three models reach 33.3\%.

\textit{\textbf{Asking for tests is easy, but judging their validity is hard.}} Ask for appropriate tests is the easiest criterion for all models (67.3\%, 63.3\% and 59.2\%), and it also shows a small gap between them. In contrast, test validity is among the hardest criteria (23.3\%, 20.0\% and 13.3\%). Within the same category, the models readily point out that tests are missing, but they rarely notice that existing tests do not really verify the behavior. Complexity as understandability risk (28.0\%, 24.0\% and 12.0\%) and functionality \& requirements (34.0\%, 21.3\% and 20.2\%) are similarly hard, and Correctness \& Behavior is the hardest category for GPT-5.6 Luna (35.8\%).

\textit{\textbf{The models have different strengths in Semantic vs.\ surface issues.}} If we group the criteria into \textit{semantic} issues, which concern what the code does (design focus, functionality \& requirements, edge cases, complexity and test validity), and \textit{surface} issues, which concern how it is written and documented (naming clarity, comments explain ``why'', coding standards and documentation). The models have different strengths. GPT-5.6 Luna and Qwen3.5-9B raise surface issues more often than semantic ones (average CorrectRate 58.3\% vs.\ 36.1\% and 27.1\% vs.\ 17.8\%), whereas the code-specialized Qwen3-Coder-30B-A3B shows the opposite pattern (19.1\% vs.\ 26.1\%), with its best results on edge cases (40.0\%) and its worst on documentation (13.3\%). Semantic issues are therefore not uniformly harder to raise; which kind of issue a model raises well depends on the model.

\textit{\textbf{Code specialization helps with code-level concerns but not with readability and non-functional concerns.}} Although the two Qwen models have a similar overall CorrectRate, their strengths differ. Qwen3-Coder-30B-A3B performs better on concerns about the code logic and structure: Design \& Architecture (25.0\% vs.\ 16.7\%), Correctness \& Behavior (23.6\% vs.\ 21.7\%) and Testing \& Verification (46.8\% vs.\ 41.8\%), with the largest differences for edge cases (40.0\% vs.\ 26.7\%), complexity (24.0\% vs.\ 12.0\%) and avoid over-engineering (40.0\% vs.\ 0.0\%). Qwen3.5-9B performs better on Readability, Maintainability \& Standards (23.6\% vs.\ 19.0\%) and Risk \& Non-Functional (42.9\% vs.\ 14.3\%), in particular for documentation (32.5\% vs.\ 13.3\%), performance (50.0\% vs.\ 16.7\%) and error handling (33.3\% vs.\ 0.0\%). The two models' gains on different criteria offset each other, which explains why their overall results are similar.

\begin{figure}[!htbp]
\centering
\includegraphics[width=\columnwidth]{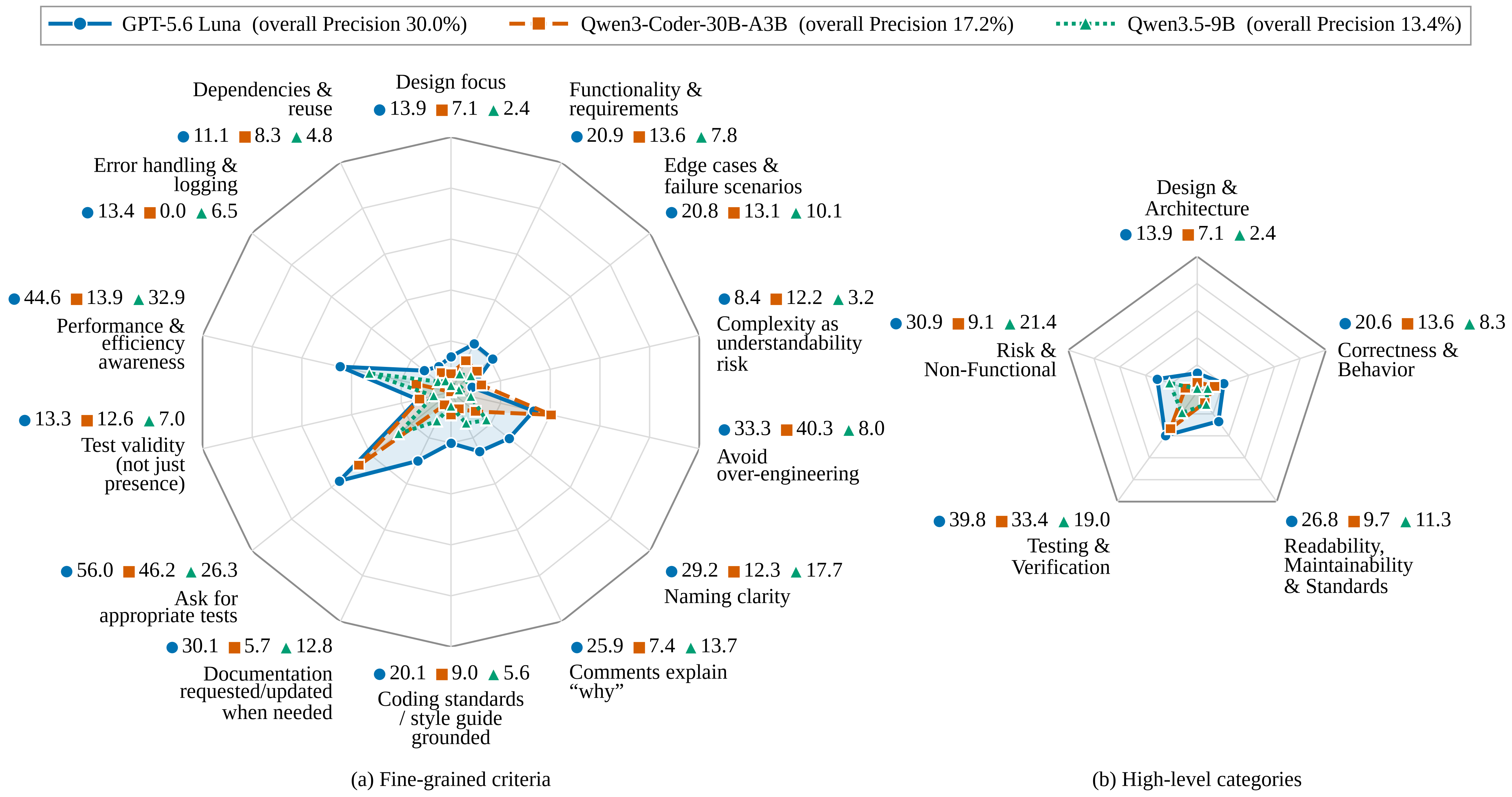}
\caption{Precision in review comment generation (Task A) per fine-grained criterion and per high-level category.}
\label{fig:task-a-precision}
\end{figure}

\textbf{\textit{Figure~\ref{fig:task-a-precision} shows that precision is low for all models and across all criteria and categories. }}Overall, only 30.0\%, 17.2\% and 13.4\% of the comments generated by GPT-5.6 Luna, Qwen3-Coder-30B-A3B and Qwen3.5-9B match a reviewer issue. Precision stays below 50\% for every criterion except ask for appropriate tests (56.0\% for GPT-5.6 Luna), and for most criteria it is below 30\% for all three models. It is particularly low for design focus (13.9\%, 7.1\% and 2.4\%), complexity as understandability risk (8.4\%, 12.2\% and 3.2\%) and dependencies \& reuse (11.1\%, 8.3\% and 4.8\%). Thus, regardless of the model and the kind of review concern, most generated comments raise concerns that the human reviewer did not raise. Because precision is a conservative measure (Section~\ref{sec:issue-judge}), some of these comments may still point to valid issues.

\rqboxc{GPT-5.6 Luna achieves the highest CorrectRate and raises every reviewer issue in 45.8\% of the instances, compared with 25.8\% and 26.4\% for Qwen3-Coder-30B-A3B and Qwen3.5-9B, respectively. All three models raise the reviewer issues far more often when the reviewer asks for tests than when the reviewer questions the validity of existing tests.}

\subsection{RQ2: Review Comment Resolution (Task B)}
\label{sec:results-task-b}

\noindent\textbf{Overall results.} 
Table~\ref{tab:task-b} shows the overall results of review comment resolution (Task B). \textbf{\textit{GPT-5.6 Luna again performs best. All three models perform much better in Task B than in Task A.}} It satisfies every requirement of the review comments in 300 of the 349 instances, a CorrectRate of 86.0\%, compared with 57.3\% for Qwen3-Coder-30B-A3B and 46.4\% for Qwen3.5-9B. The MeanRSR follows the same ranking (88.6\%, 64.8\% and 53.3\%) and is higher than the CorrectRate for all models, which shows that many incorrect patches still satisfy some of the reviewer's requirements. This gap is larger for the two Qwen models (7.5 and 6.9 percentage points) than for GPT-5.6 Luna (2.6 points), so the weaker models more often resolve a request only partially. Finally, all three models perform much better in Task B than in Task A, where their CorrectRates are 45.8\%, 25.8\% and 26.4\%. Once a reviewer has identified an issue, the models can usually resolve it, but they find it much harder to identify the issue themselves.

\textbf{\textit{Unlike in review comment generation (Task A), the code-specialized Qwen3-Coder-30B-A3B clearly outperforms Qwen3.5-9B in Task B (57.3\% vs.\ 46.4\%).}} A large part of this difference comes from empty candidate patches. Qwen3.5-9B produces no patch for 85 instances (24.4\%), which account for 45.5\% of its incorrect instances, whereas Qwen3-Coder-30B-A3B produces only two empty patches and GPT-5.6 Luna none. When Qwen3.5-9B does produce a patch, it is correct in 61.4\% of the instances (162 of 264), which is close to Qwen3-Coder-30B-A3B. Its lower overall CorrectRate is thus mainly caused by failing to complete the task rather than by producing wrong changes.

\begin{table}[!htbp]
\centering
\scriptsize
\renewcommand{\arraystretch}{1}
\resizebox{\columnwidth}{!}{%
\begin{tabular}{|>{\scriptsize\raggedright\arraybackslash}p{5.2cm}|>{\scriptsize\raggedleft\arraybackslash}p{2.2cm}|>{\scriptsize\raggedleft\arraybackslash}p{2.2cm}|>{\scriptsize\raggedleft\arraybackslash}p{2.2cm}|}
\hline
\rowcolor{gray!20}
\textbf{Measure} & \textbf{GPT-5.6 Luna} & \textbf{Qwen3-Coder-30B-A3B} & \textbf{Qwen3.5-9B} \\
\hline
Correct instances & 300 & 200 & 162 \\ \hline

Incorrect instances & 49 & 149 & 187 \\ \hline
Empty candidate patches & 0 & 2 & 85 \\ \hline

CorrectRate & 86.0\% & 57.3\% & 46.4\% \\ \hline
MeanRSR & 88.6\% & 64.8\% & 53.3\% \\ \hline
\end{tabular}
}
\caption{Results of review comment resolution (Task B) over the 349 instances. Note that the incorrect instances include instances that produce empty candidate patches.}
\label{tab:task-b}
\end{table}

\begin{figure}[!htbp]
\centering
\includegraphics[width=\columnwidth]{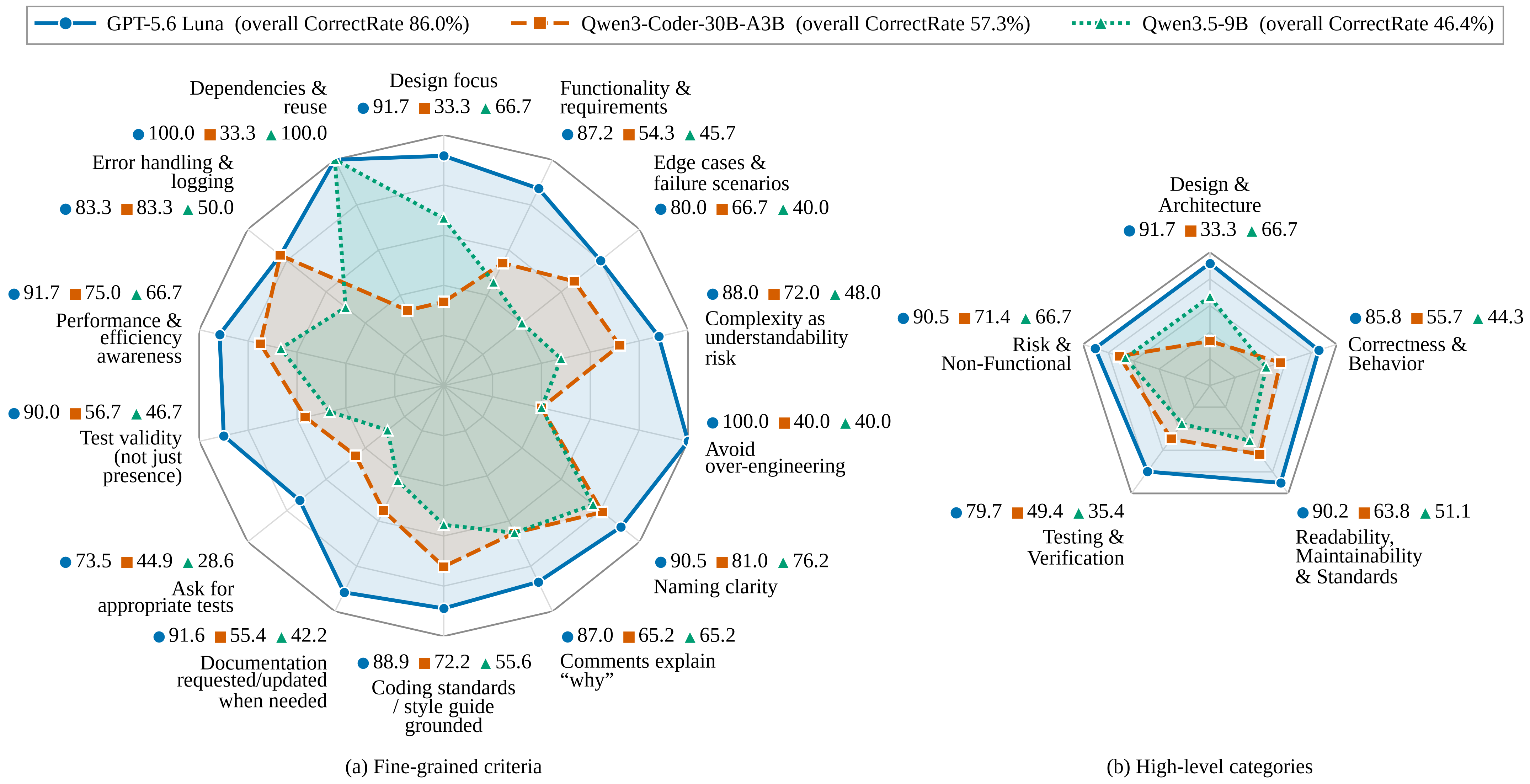}
\caption{CorrectRate in review comment resolution (Task B) per fine-grained criterion and per high-level category.}
\label{fig:task-b-correctrate}
\end{figure}

\begin{figure}[!htbp]
\centering
\includegraphics[width=\columnwidth]{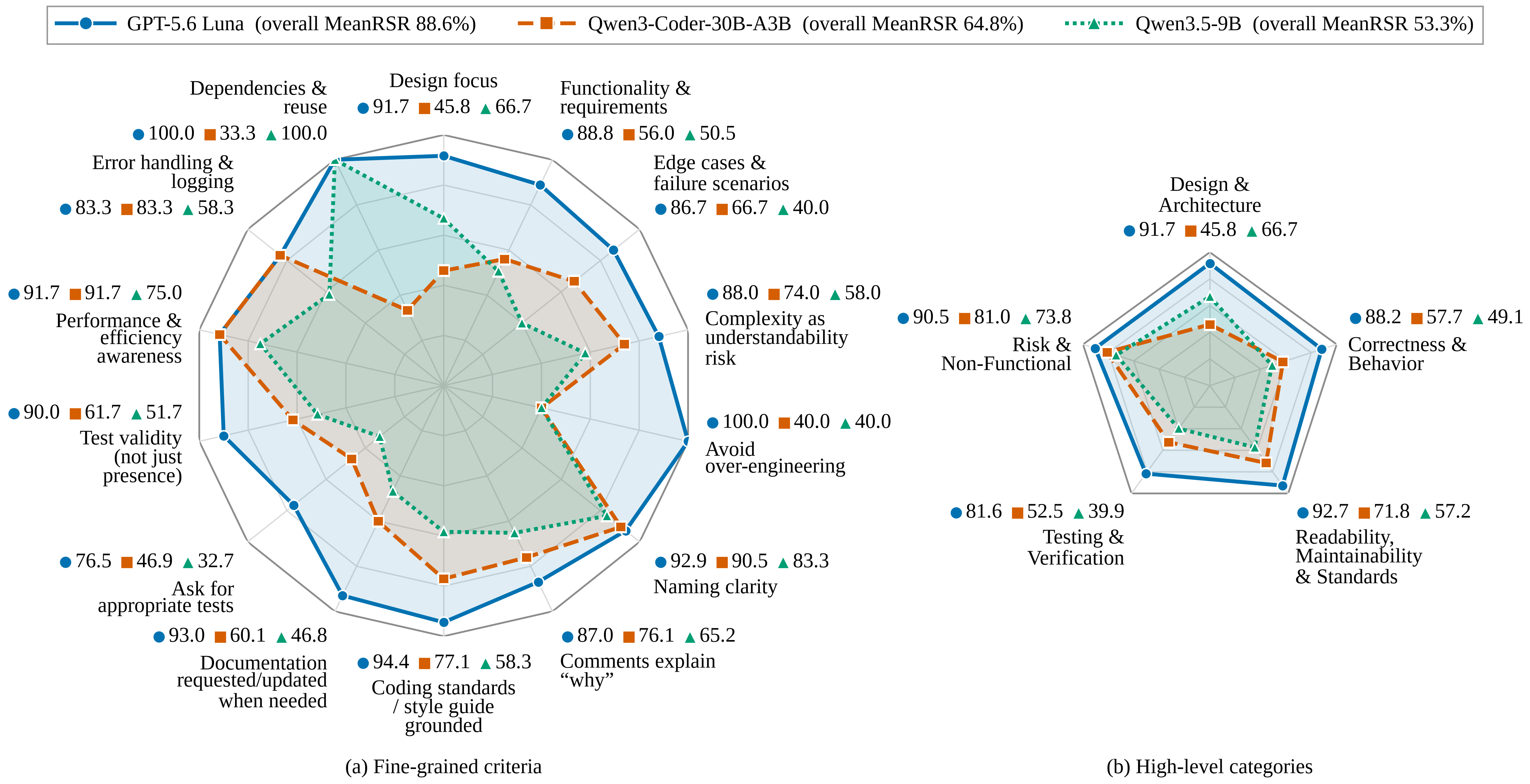}
\caption{MeanRSR in review comment resolution (Task B) per fine-grained criterion and per high-level category.}
\label{fig:task-b-mean-rsr}
\end{figure}

\noindent\textbf{Results per criterion and category.} Figures~\ref{fig:task-b-correctrate} and~\ref{fig:task-b-mean-rsr} show the CorrectRate and MeanRSR of each model for each fine-grained criterion and high-level category. MeanRSR is equal to or higher than CorrectRate for every criterion, and the two metrics show the same patterns, so we discuss CorrectRate below.

\textit{\textbf{GPT-5.6 Luna resolves most comments of every kind.}} GPT-5.6 Luna reaches a CorrectRate of at least 80\% on 13 of the 14 criteria and at least 79.7\% in every category. It has the highest CorrectRate on every criterion, tying Qwen3-Coder-30B-A3B on error handling \& logging (83.3\%) and Qwen3.5-9B on dependencies \& reuse (100\%). The two Qwen models vary much more across criteria, from 33.3\% to 83.3\% for Qwen3-Coder-30B-A3B and from 28.6\% to 100\% for Qwen3.5-9B. The difficulty of resolving a comment therefore depends strongly on its criterion for the weaker models but hardly for GPT-5.6 Luna.

\textit{\textbf{Requests for tests are easy to raise but hard to resolve.}} Ask for appropriate tests is the hardest criterion for GPT-5.6 Luna (73.5\%) and Qwen3.5-9B (28.6\%) and among the hardest for Qwen3-Coder-30B-A3B (44.9\%). Testing \& Verification is also the category with the lowest CorrectRate for GPT-5.6 Luna and Qwen3.5-9B (79.7\% and 35.4\%). This is the opposite of review comment generation (Task A), where asking for tests is the easiest criterion for all models. Pointing out that tests are missing is easy, but writing tests that cover the requested behavior requires a substantial and correct code change. In contrast, naming clarity is among the easiest criteria to resolve for all models (90.5\%, 81.0\% and 76.2\%) and shows the smallest gap between them, because a rename is a small, local change.

\textit{\textbf{Qwen3-Coder-30B-A3B leads Qwen3.5-9B on most criteria.}} Qwen3-Coder-30B-A3B has a higher CorrectRate than Qwen3.5-9B on 10 of the 14 criteria and in four of the five categories, with the largest differences for error handling \& logging (83.3\% vs.\ 50.0\%), edge cases \& failure scenarios (66.7\% vs.\ 40.0\%) and complexity as understandability risk (72.0\% vs.\ 48.0\%). Qwen3.5-9B is better only for design focus (66.7\% vs.\ 33.3\%) and dependencies \& reuse (100\% vs.\ 33.3\%), which makes Design \& Architecture the only category in which it leads. Both of these criteria contain few instances, so a few instances decide the difference.

\rqboxc{GPT-5.6 Luna again performs best. All three
models perform much better in Task B (review comment resolution) than in Task A (review comment generation). Unlike in review comment generation (Task A), the code-specialized
Qwen3-Coder-30B-A3B clearly outperforms Qwen3.5-9B in Task B (57.3\% vs. 46.4\%) on most criteria. Requests for tests are easy to raise but hard to resolve.}

\subsection{RQ3: Analysis of Failed Cases}
\label{sec:results-rq4}
\label{sec:disc-method}

In this research question, we study the main reasons for the failures of the models in review comment generation (Task A) and review comment resolution (Task B). For this purpose, we analyze a sample of the failed instances of each model and task. To understand why the models fail, we have studied their failed cases in both tasks. A failed case is an instance judged Incorrect. In review comment generation (Task A), this means that the review raises none of the reviewer issues. In review comment resolution (Task B), it means that RRSJ judges the candidate patch Incorrect. GPT-5.6 Luna, Qwen3-Coder-30B-A3B and Qwen3.5-9B have 141, 236 and 226 failed instances in review comment generation (Task A) and 49, 149 and 187 failed instances in review comment resolution (Task B), respectively. From the failed instances of each model and task, we have drawn a random sample of 30 instances with a fixed random seed, which gives 180 cases. For each case, we have read the ground-truth comments, the output of the judge, the generated review or candidate patch, the ground-truth patch and the trajectory of the run. Table~\ref{tab:failure-types} summarizes the error type for each model.

\begin{table}[!htbp]
\centering
\renewcommand{\arraystretch}{1}
\resizebox{\columnwidth}{!}{%
\begin{tabular}{|>{\scriptsize\raggedright\arraybackslash}p{1.8cm}|>{\scriptsize\raggedright\arraybackslash}p{2.4cm}|>{\scriptsize\raggedright\arraybackslash}p{6.2cm}|>{\scriptsize\raggedleft\arraybackslash}p{1.5cm}|>{\scriptsize\raggedleft\arraybackslash}p{2.0cm}|>{\scriptsize\raggedleft\arraybackslash}p{1.5cm}|}
\hline
\rowcolor{gray!10}
\textbf{Task} & \textbf{Failure Type} & \textbf{What the Model Does} & \textbf{GPT-5.6 Luna} & \textbf{Qwen3-Coder-30B-A3B} & \textbf{Qwen3.5-9B} 
\\
\hline
\multirow{4}{=}{Review comment generation (Task A)} & Incorrect concern & The review raises other problems. None of its comments is about any reviewer issue. & \textbf{14} & \textbf{13} & 8 \\ \cline{2-6}
 & Partial match & A comment is about the same code and topic as a reviewer issue, but it misses the reviewer's main point, covers only part of the issue or asks for a different change. & 13 & 8 & 7 \\ \cline{2-6}
 & Empty review & The run ends without any valid review comment. & 3 & 9 & \textbf{15} \\ \cline{2-6}
 & \textbf{Total} & & \textbf{30} & \textbf{30} & \textbf{30} \\ \hline
\multirow{5}{=}{Review comment resolution (Task B)} & Incomplete patch & The patch correctly makes part of what has been asked and leaves the rest. For example, it changes some of the requested locations but not all of them, or it makes the same main change as the developer but leaves another requirement of the review comments unmet. & \textbf{16} & 12 & 8 \\ \cline{2-6}
 & Incorrect change & The patch changes the code for the unmet requirement, but the change is wrong, for example wrong logic, a wrong location, a misread suggestion, a broken edit or a code comment instead of code. & 10 & \textbf{17} & 9 \\ \cline{2-6}
 & Empty patch & The run ends before the model changes any file, in most cases because the model repeats the same command until the environment stops the run. The candidate patch is empty. & 0 & 0 & \textbf{13} \\ \cline{2-6}
 & Invented information & The request needs a fact that the model cannot know, such as the name of a contributor, and the model fills it in with an invented or placeholder value. & 4 & 1 & 0 \\ \cline{2-6}
 & \textbf{Total} & & \textbf{30} & \textbf{30} & \textbf{30} \\ \hline
\end{tabular}
}
\caption{Failure types in the sampled failed cases. For each model and task, the most frequent failure type is shown in bold.}
\label{tab:failure-types}
\end{table}

\noindent\textbf{Task A}  In most failed cases of review comment generation (Task A), the model writes review comments on the right code, but none of its comments raises the reviewer issue. Of the 90 sampled failed cases, the model writes at least one review comment in 63 cases and no review comment in the other 27 cases (Empty review). In 35 of these 63 cases, the comments of the model are about other problems than the reviewer issues (Incorrect concern). In the remaining 28 cases, a comment of the model is about the same code and topic as a reviewer issue, but it misses the reviewer's main point or asks for a different change (Partial match). The measurements over all failed instances agree with this picture. For all three models, most failed reviews with at least one comment contain a comment that points within five lines of a line that the reviewer has commented on, which shows that the models look at the right code. In addition, the three runs of stage two of the issue-level judge agree in almost all failed instances that the review raises no reviewer issue, which shows that these failures are not caused by disagreement between the judge runs.

Most of these failures are not caused by a lack of information, because the model usually has access to the information that it needs to raise the reviewer issue. For each of the 90 sampled cases, we have also noted where the information that is needed to raise the reviewer issue can be found. In 88 of the 90 cases, this information is in the changed lines or in other code of the repository, which the model can read. For example, in sympy pull request 15286, the reviewer has pointed out Unicode minus signs in a docstring. GPT-5.6 Luna writes nine comments on the same file, but none of them mentions the minus signs.

A possible reason why the models choose a different concern lies in the kind of issue that they miss. In 46 of the 63 sampled cases with at least one generated comment, the missed issue is a small change to readability or style, such as a clearer name, or it depends on a convention, process or domain knowledge of the project. Such issues reflect what the project and its reviewer prefer, and not whether the code works. The code itself therefore gives little sign that the reviewer will ask for them. \textbf{Therefore, the models usually have the information and look at the right code, but they raise a different concern than the reviewer, because many reviewer issues reflect preferences of the project that are difficult to anticipate from the code.}

\noindent\textbf{Task B} \textbf{Different models have different error patterns.} GPT-5.6 Luna fails rarely in review comment resolution (Task B), and a frequent failure is an incomplete patch, which makes part of what has been asked and leaves the rest. For example, in astropy pull request 8715, the reviewer has made two suggestions that use \texttt{config.get('verify', 'ignore')}, and GPT-5.6 Luna applies the first one but not the second. Such failures become more frequent as the request grows. For all three models, instances with three or more requirements fail more often than instances with one or two requirements. For example, GPT-5.6 Luna fails in 24.1\% of the instances with three or more requirements, compared with 13.1\% of the instances with one or two requirements. A possible reason is that the models carry out the main part of a request but do not check whether every requested location or detail is covered. Therefore, requests with more requirements fail more often.

The most frequent failure of Qwen3-Coder-30B-A3B is an incorrect change, in which the model changes the code for the request, but the change is wrong. RRSJ also finds a destructive change in its candidate patches more often than in those of the other two models. For example, in scikit-learn pull request 10459, Qwen3-Coder-30B-A3B replaces \texttt{np.isfinite(X).all()} with \texttt{np.isfinite(X).any()}, which weakens the existing check for infinite values. A possible reason is that the model rarely tests its change. Therefore, a broken edit that is not obvious in the diff remains undetected.

The most frequent failure of Qwen3.5-9B is an empty candidate patch, which means that the run has ended without any change to the code. A run is stopped when the model proposes the same command eight times in a row, and 75 of the 85 empty candidate patches of Qwen3.5-9B come from such stopped runs. In most stopped runs of this model, the repeated command displays or searches files, such as the same \texttt{sed -n} view. The same behavior also causes most of the empty reviews of Qwen3.5-9B in review comment generation (Task A). A possible reason is that the model sometimes does not use the output that it has already received to decide on its next step, since a command that displays or searches files returns the same output each time. Therefore, the model keeps reading the code and does not move on to editing it.

The models also try to fill facts that they cannot know. When a request needs a fact such as the name of a contributor or the number of a pull request, the model sometimes writes an invented value instead of reporting that the information is missing. For example, GPT-5.6 Luna adds ``OpenAI'' to the list of authors of pytest. \textbf{Therefore, each model fails for a different main reason. GPT-5.6 Luna often covers only part of a request, Qwen3-Coder-30B-A3B makes wrong or destructive edits that it does not test, and Qwen3.5-9B repeats reading commands until the run is stopped without a patch.}

\label{sec:disc-implications}

\section{Implications}
\label{sec:implications}

Our results point to four directions for improving LLMs for code review.

\textbf{Train issue detection separately from issue resolution.} All three models resolve issues far better than they raise them: their CorrectRate is 86.0\%, 57.3\% and 46.4\% in review comment resolution (Task B), but only 45.8\%, 25.8\% and 26.4\% in review comment generation (Task A). Once a reviewer has named the issue, the models can usually fix it, so the main bottleneck is detection. Training data for code review should therefore include examples in which the model must localize and describe an issue without any hint, rather than only examples that pair a review comment with its fix. The reward should favor comments that match the issues that real reviewers raised and developers acted on, which our pipeline can identify automatically and at scale. Because human reviews do not cover every issue~\citep{IntroPaper7}, such a reward should not heavily penalize valid comments that the reviewer did not raise.

\textbf{Prioritize distillation where the gap between models is largest.} Using the outputs of a stronger model as teacher data for smaller models is most promising for Readability, Maintainability \& Standards, where GPT-5.6 Luna exceeds both Qwen models by 28 to 33 percentage points in Task A (51.7\% vs.\ 19.0\% and 23.6\%), in particular for naming clarity (61.9\% vs.\ 19.0\% and 28.6\%), comments that explain ``why'' (65.2\% vs.\ 21.7\% and 30.4\%) and documentation (59.0\% vs.\ 13.3\% and 32.5\%). For testing concerns, the gap is small: for ask for appropriate tests, the models reach 67.3\%, 63.3\% and 59.2\%, and for test validity, 23.3\%, 20.0\% and 13.3\%. Distilling from the stronger model would add little here, because the teacher itself is weak on test validity.

\textbf{Teach models to judge whether tests check behavior.} Test validity is among the weakest criteria for all models in Task A, and it is the weakest one for GPT-5.6 Luna. The models readily notice that tests are missing, but they rarely notice that existing tests do not verify the intended behavior. Training data for this skill can be generated automatically. For example, test suites can be constructed with and without assertions on the behavior under change, and mutation testing can label a test as weak when it still passes after the behavior has been altered. A model trained to flag tests that run but do not check the behavior would target this weakness directly, without manual labeling.

\textbf{Improve repository exploration during review.} Some review issues cannot be identified from the diff alone. In our failure analysis, the missed issue required comparing the change with other code, documentation or conventions in the repository in 5 of 30 cases for GPT-5.6 Luna and 9 of 30 for Qwen3-Coder-30B-A3B. Review agents should therefore be trained to explore the repository, for example by searching for related call sites, similar functions and project conventions, before writing comments. One way to obtain such behavior is to distill the exploration trajectories of a stronger model that raised the issue. For Qwen3.5-9B, however, 24 of 30 missed issues were visible in the diff, so a smaller model must first become better at detecting issues in the changed code before broader exploration can help.

\subsection{Threats to Validity}
\label{sec:threats}

\textbf{Internal validity.} The construction of the benchmark involves manual verification, which can be affected by the subjective judgment of the annotators. To mitigate this threat, the first two authors verified each output of the annotation pipeline independently against the taxonomy and the history of the pull request, and they resolved every disagreement through discussion until they reached a consensus. Before discussion, their agreement measured by Cohen's kappa~\citep{cohen1960kappa} was 0.88 for eligibility, 0.70 for criterion labeling and 0.78 for resolution commit linking.

Both tasks are evaluated with LLM judges. LLM judgments can vary between runs, and LLM judges can favor items because of where they appear in the input~\citep{judgepositionbias}. To mitigate this threat, we used GPT-6 Luna as the judge in both tasks. It is not one of the evaluated models, so no model judged its own output, which avoids the self-preference bias of LLM judges~\citep{selfpreference}. In review comment generation (Task A), we run the second stage of the issue-level judge three times with different orders of the reviewer issues and the generated comments, and an issue counts as raised when at least two of the three runs say so. In review comment resolution (Task B), we run RRSJ (LLM-as-a-Judge) three times on each instance with different seeds, and the final decision for each requirement is a majority vote over the three runs. In both tasks, the reviewer issues and the requirement checklists are derived once, and all three models are judged against these same references.

\textbf{External validity.} The performance of the models in review comment generation (Task A) and review comment resolution (Task B) is measured on review comments from 10 open-source Python projects (Astropy, Django, Matplotlib, pylint, pytest, Requests, scikit-learn, Sphinx, SymPy and xarray), and it may differ on the review comments of other projects. To mitigate this threat, we built \ourtool from real pull requests of these projects in the test split of SWE-bench~\citep{jimenez2023swe}, which come from different domains, such as web development (Django) and scientific computing (scikit-learn and SymPy). In addition, we derived the 14 fine-grained criteria from the code review guidelines published by Google~\citep{googlelookingfor,googlestandard}, Microsoft~\citep{msinclusion} and Swimm~\citep{swimmchecklist}, so the criteria are not specific to the projects in our benchmark. Moreover, the differences in performance that we observe between the evaluated models may not hold for other LLMs. To mitigate this threat, we evaluated the commercial model GPT-5.6 Luna and the open-weight models Qwen3-Coder-30B-A3B and Qwen3.5-9B, which differ in size and in their specialization for code.
\section{Conclusion}
\label{sec:conclusion}

In this paper, we have presented \ourtool, a fine-grained benchmark that evaluates LLMs on review comment generation (Task A) and review comment resolution (Task B) using the same 500 review comments from 240 pull requests, grouped into 349 instances. Our evaluation of GPT-5.6 Luna, Qwen3-Coder-30B-A3B and Qwen3.5-9B shows that all three models perform much worse in Task A than in Task B. Their CorrectRate is 45.8\%, 25.8\% and 26.4\% in Task A, compared with 86.0\%, 57.3\% and 46.4\% in Task B, respectively. The results also differ across the fine-grained criteria. For example, ask for appropriate tests is the easiest criterion for all models in Task A, but it is the hardest criterion to resolve for GPT-5.6 Luna and Qwen3.5-9B in Task B.

These results point to directions for improving LLMs for code review, such as training issue detection separately from issue resolution and teaching models to judge whether tests check behavior. By labeling each review comment with a fine-grained criterion and tracing it to its resolution commit, \ourtool provides a foundation for evaluating the specific review abilities of LLMs. In future work, we plan to extend \ourtool to other programming languages and to evaluate more LLMs and LLM-based agents.

\appendix

\bibliographystyle{elsarticle-harv}
\bibliography{references}

\end{document}